\documentclass[aps,prd,onecolumn,11pt,nofootinbib]{revtex4-2}
\usepackage[T1]{fontenc}
\usepackage{lmodern}
\usepackage{graphicx}
\usepackage{amsmath}
\usepackage{bm}
\usepackage{dcolumn}
\usepackage[colorlinks=true,allcolors=blue]{hyperref}
\usepackage{orcidlink}

\newcommand{\figw}{0.6\textwidth}
\newcommand{\figwsmall}{0.45\textwidth}
\newcommand{\tabw}{0.6\textwidth}
\newcommand{\widetabfont}{\scriptsize}
\AtBeginDocument{\emergencystretch=2em}

\newif\ifwideeq
\wideeqtrue

\begin{document}

\title{HL-LHC sensitivity to single production of a vectorlike quark with charge 5/3 in same-sign dilepton final states}

\author{Ali Can Canbay\,\orcidlink{0000-0003-4602-473X}}
\email{acanbay@ankara.edu.tr}
\affiliation{Department of Physics, Ankara University, 06100 Ankara, T\"urkiye}

\begin{abstract}
The sensitivity of the high-luminosity LHC ($\sqrt{s} = 14$~TeV, 3~ab$^{-1}$) to single production of the vectorlike quark $X$ with charge $5/3$ is studied in the process $pp \to Xtq$, $X \to W^{+}t$ (charge conjugation included), in the final state with two same-sign leptons, a $b$ jet, a forward jet and missing transverse momentum. The $X$--$W$--$t$ coupling is left-handed and corresponds to the $(X,T,B)$ triplet. The results are obtained, taking the width of $X$ into account, on a grid of 260 points that covers the range $m_X = 1000$--$3500$~GeV and $\kappa_W = 0.1$--$1.0$, for the region $\Gamma_X/m_X \le 0.5$. The events are simulated at 24 points chosen with a design of experiments, the signal and the background are separated with a single parametrized neural network that takes the mass and the coupling as inputs, and the signal templates at the other points are obtained with a neural network model validated at points not used in the training. The background includes the Standard Model processes that give a same-sign lepton pair and the events in which the electron charge is mismeasured. The limits and the discovery significance are calculated from the binned profile likelihood of the network output with asymptotic formulas, which are validated with pseudo-experiments. Without background uncertainty, masses up to 1800 (2970)~GeV are expected to be excluded at 95\% confidence level for $\kappa_W = 0.1$ (0.4), and 5$\sigma$ discovery is expected up to 1030 (2470)~GeV. The expected exclusion limits for $\Gamma_X/m_X = 0.1$, 0.2 and 0.3 are 2540, 2750 and 2860~GeV, above the existing limits from the LHC. A bin-to-bin independent background uncertainty of 20\% lowers the exclusion limits by at most 40~GeV.
\end{abstract}

\maketitle

\section{Introduction}
\label{sec:intro}

Both chiral components of a vectorlike quark are in the same representation of $SU(3)_\mathrm{c} \times SU(2)_\mathrm{L} \times U(1)_Y$. Its mass does not come from a Yukawa coupling to the Higgs doublet, and such quarks are compatible with the Higgs data~\cite{Aguilar-Saavedra:2013qpa}. They appear in the $E_6$ grand unified model~\cite{Gursey:1975ki,Gursey:1978fu}, in composite Higgs and little Higgs models and in models where the quarks propagate in extra dimensions~\cite{Aguilar-Saavedra:2013qpa,Buchkremer:2013bha,Deandrea:2021vje}; the common prediction of the last three models is the existence of top quark partners~\cite{Buchkremer:2013bha}. In composite Higgs models a realistic Higgs mass requires the top quark partners to be relatively light~\cite{Matsedonskyi:2012ym}.

Among these partners, $X$ with electric charge $5/3$ has a special place. In composite Higgs models the custodial symmetry that protects the $Zb\bar{b}$ coupling from large corrections~\cite{Agashe:2006at} requires the existence of a partner with charge $5/3$~\cite{Contino:2006qr,Contino:2008hi}; in some minimal composite Higgs models $X$ is among the lightest partners~\cite{Matsedonskyi:2012ym,DeSimone:2012fs}. Among the multiplets that can mix with the Standard Model quarks through renormalizable couplings, $X$ is found only in the $(X,T)$ doublet and in the $(X,T,B)$ triplet; the $X$--$W$--$t$ coupling is predominantly right-handed in the doublet and predominantly left-handed in the triplet~\cite{Aguilar-Saavedra:2013qpa}. Because of its charge, $X$ decays among the Standard Model particles only into a $W^{+}$ boson and an up-type quark; when it mixes with the third generation the only decay channel is $X \to W^{+} t$~\cite{Aguilar-Saavedra:2013qpa,Buchkremer:2013bha}. Since the $W$ boson from the decay of the top quark is also positively charged, the leptonic decay of the two $W$ bosons gives two same-sign leptons. This final state has been used in studies of both the pair and the single production of $X$~\cite{Contino:2008hi,Mrazek:2009yu,Dissertori:2010ug,Cacciapaglia:2012dd,DeSimone:2012fs,Matsedonskyi:2014mna,Chen:2016yfv}.

At the Large Hadron Collider (LHC) $X$ is produced in two ways: in pairs and singly. The cross section of the $X\bar{X}$ pairs produced through QCD is determined by the mass alone, and this cross section decreases rapidly because the phase space of two heavy particles shrinks with the mass~\cite{Contino:2008hi,Deandrea:2021vje}. In electroweak single production there is a single heavy particle in the final state; in the narrow-width approximation the cross section scales with the square of the $X$--$W$--$t$ coupling, and it exceeds pair production when the mass is large enough~\cite{Contino:2008hi,Aguilar-Saavedra:2013qpa,Deandrea:2021vje}. In single production $X$ is accompanied by a high-energy jet in the forward region~\cite{Backovic:2014uma}. The same coupling also determines the width of $X$. In the region where single production is large the width is also large, and finite-width effects become important~\cite{Deandrea:2021vje}. For this reason the sensitivity to single production should be evaluated in the plane in which the mass and the coupling vary together.

ATLAS and CMS have searched for $X$ in pair production at 13~TeV. The CMS search in the single-lepton channel with the full Run~2 data (138~fb$^{-1}$) excludes masses up to 1630~GeV for a right-handed $X$~\cite{CMS:2026hbo}. In the CMS search that combines the same-sign dilepton and single-lepton channels with the 2016 data (35.9~fb$^{-1}$), the limit is 1300~GeV for the left-handed coupling and 1330~GeV for the right-handed coupling~\cite{CMS:2018ubm}. The 1460~GeV limit given by ATLAS with 139~fb$^{-1}$ for pair-produced $B \to Wt$ also holds for $X$, which gives the same final state~\cite{ATLAS:2022tla}. With the 2015--2016 data, ATLAS gave a limit of 1190~GeV for pair production in final states with two same-sign leptons or three leptons; when single production is also taken into account, the limit rises to 1600~GeV for an $X$--$W$--$t$ coupling of 1.0~\cite{ATLAS:2018alq}. The most recent search in single production is the CMS search in the single-lepton channel with the 2016 data; for a left-handed $X$, limits of 920, 1300 and 1450~GeV were obtained at $\Gamma_X/m_X = 0.1$, 0.2 and 0.3, respectively~\cite{CMS:2018dcw}.

For the high-luminosity LHC~\cite{ZurbanoFernandez:2020cco} (HL-LHC; $\sqrt{s} = 14$~TeV, 3~ab$^{-1}$), the single production of $X$ has been addressed in phenomenological studies. In the same-sign dilepton final state, Han \textit{et al.}~\cite{Han:2023jzm} showed that for the left-handed coupling the values $\kappa > 0.10$ at $m_X = 1300$~GeV and $\kappa > 0.17$ at 2000~GeV can be excluded. For the right-handed $(X,T)$ doublet in the same final state, Liu \textit{et al.}~\cite{Liu:2024hvp} found exclusion up to 2450~GeV in the range $g^{\ast} \le 0.4$, and Shang and Sun~\cite{Shang:2023ebe} up to 1680~GeV for $\sin\theta_R = 0.2$. In the hadronic final state, Canbay and Çakır~\cite{Canbay:2023vmj} obtained exclusion up to 2364~GeV for $\Gamma_X/m_X = 0.1$. These studies use the narrow-width approximation, cut-based selections and single-bin counting formulas for the significance, and they generate events at a few mass points.

In this work the expected exclusion limits and the discovery reach are studied for the single production $pp \to Xtq$ (charge conjugation included) at the HL-LHC, in the decay $X \to W^{+} t$ and in the final state with two same-sign leptons, a $b$ jet, a forward jet and missing transverse momentum. The coupling is left-handed and corresponds to the $(X,T,B)$ triplet. The results are calculated in the $(m_X, \kappa_W)$ plane, taking the width of $X$ into account, on a grid of 260 points that covers the range $m_X = 1000$--$3500$~GeV and $\kappa_W = 0.1$--$1.0$, and they are given for the region $\Gamma_X/m_X \le 0.5$.

The background consists of two components: Standard Model processes that give a same-sign lepton pair, and events in which the electron charge is mismeasured. The component from charge mismeasurement is estimated with the performance expected by ATLAS for the HL-LHC~\cite{ATLAS:2019xli}. The kinematics of the signal changes with the mass; since the coupling determines the width, the mass distribution of $X$ also broadens with the coupling. For this reason the signal and the background are separated over the whole plane with a single parametrized neural network that takes the mass and the coupling as inputs~\cite{Baldi:2016fzo,Anzalone:2022hrt}. Instead of performing event generation and detector simulation at every point of the plane, the events are generated at 24 points chosen with a design of experiments that covers the plane evenly~\cite{Morris:1995}. The signal templates at the other points of the grid are obtained with a neural network model developed for this purpose: the cross section is taken directly from the calculation, while the signal efficiency and the shape of the network output are learned as functions of the mass and the coupling from 20 of the 24 points. The model is validated at four points not used in the training, and the interpolation uncertainty measured at these points is added to the likelihood; in this way the results are obtained at all 260 points of the grid. The approach builds on the methods of histogram interpolation~\cite{Baak:2014fta,ATLAS:2024auw} and of the prediction of the signal efficiency with machine learning~\cite{Bertone:2016mdy}. To make use of the shape information of the network output, the limits and the discovery significance are calculated with a binned profile likelihood~\cite{Cranmer:2012sba,Cowan:2010js,Heinrich:2021gyp}; the asymptotic formulas used in this calculation are validated with pseudo-experiments.

The paper is organized as follows. The model and the cross sections are described in Sec.~\ref{sec:theory}, the event generation in Sec.~\ref{sec:generation}, the event selection in Sec.~\ref{sec:selection}, the signal-background discrimination in Sec.~\ref{sec:discrimination}, the signal interpolation in Sec.~\ref{sec:interpolation}, and the statistical analysis in Sec.~\ref{sec:statistics}. The findings are presented in Sec.~\ref{sec:results}; the conclusions of the work are given in Sec.~\ref{sec:conclusions}.
\section{Theoretical framework}
\label{sec:theory}

In this work $X$ is assumed to couple only to the third-generation quarks; in this case the only decay channel is $X \to W^{+} t$~\cite{Aguilar-Saavedra:2013qpa}.

The signal is calculated with the \textsc{VLQ\_v4\_4FNS} model~\cite{Fuks:2016ftf,Cacciapaglia:2018qep}. The interaction of $X$ with the $W$ boson and the top quark is given by the term
\begin{equation}
\mathcal{L} \supset \frac{g}{\sqrt{2}}\,\kappa_W\,\bar{X}\,\gamma^{\mu} W^{+}_{\mu} P_\mathrm{L}\, t + \mathrm{h.c.}
\label{eq:lagrangian}
\end{equation}
Here $g$ is the weak coupling constant and $P_\mathrm{L}$ is the left-handed projection operator. $\kappa_W$ is the left-handed coupling of the model (\texttt{KXL3}); the right-handed coupling is set to zero. The model is thus reduced to two free parameters: the mass of $X$, $m_X$, and the coupling $\kappa_W$. The left-handed coupling corresponds to the $(X,T,B)$ triplet~\cite{Aguilar-Saavedra:2013qpa}.

\begin{figure}[tb]
\centering
\includegraphics[width=\figwsmall]{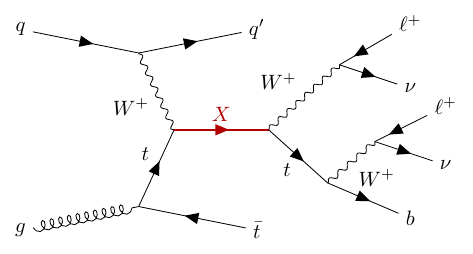}
\caption{Representative Feynman diagram of the signal process for $X$; the production of $\bar{X}$ is its charge conjugate.}
\label{fig:feynman}
\end{figure}

The process studied is the single production $pp \to X t q$, together with its charge conjugate (Fig.~\ref{fig:feynman}). In the dominant contribution, $X$ is formed by the fusion of the $W$ boson emitted by the incoming light quark with the top quark from gluon splitting~\cite{Han:2023jzm,Shang:2023ebe}; the scattered light quark $q$ mostly leaves a jet in the forward region. The $W$ boson from the decay of $X$ and the $W$ boson in the decay of the top quark that also comes from $X$ have the same charge. Events in which both decay leptonically contain two same-sign leptons, at least one $b$ jet, missing transverse momentum and a forward jet; in this work lepton ($\ell$) refers to an electron or a muon.

At fixed mass the width of $X$ increases with $\kappa_W^{2}$; the coupling that gives a certain $\Gamma_X/m_X$ ratio decreases as the mass increases. The analysis is performed on a grid of 260 points that covers the range $m_X = 1000$--$3500$~GeV in steps of 100~GeV and the range $\kappa_W = 0.1$--$1.0$ in steps of 0.1. When the grid was designed, the couplings that correspond to certain $\Gamma_X/m_X$ ratios were calculated with VLQcalc~\cite{Canbay:VLQcalc}; the lines of constant $\Gamma_X/m_X$ in the results are obtained from the widths calculated by MadGraph5\_aMC@NLO~\cite{Alwall:2014hca} at every grid point.

The narrow-width approximation assumes that the particle is produced on its mass shell, and it is valid when the width is small compared with the mass~\cite{Berdine:2007uv}. Since the widths on the grid go beyond this condition, the signal is calculated with the resonant diagrams in which $X$ is produced with its full width within the process and decays into $Wt$. As the width increases, the production and the decay cannot be separated from each other, and the interference with the nonresonant diagrams becomes important~\cite{Deandrea:2021vje}. Reference~\cite{Deandrea:2021vje} limits the width-to-mass ratio to 50\% because the reliability of the interpretation would become questionable for larger values; ATLAS, when combining the single-production searches for vectorlike quarks, also limits its interpretation to the same region, in which the corrections it applies for the finite width and the nonresonant contributions are valid~\cite{ATLAS:2024xdc}. Accordingly, the results are given for the region $\Gamma_X/m_X \le 0.5$; the points in the rest of the grid support the classifier and the interpolation at the boundary of this region (Sec.~\ref{sec:generation}).

\begin{figure}[tb]
\centering
\includegraphics[width=\figw]{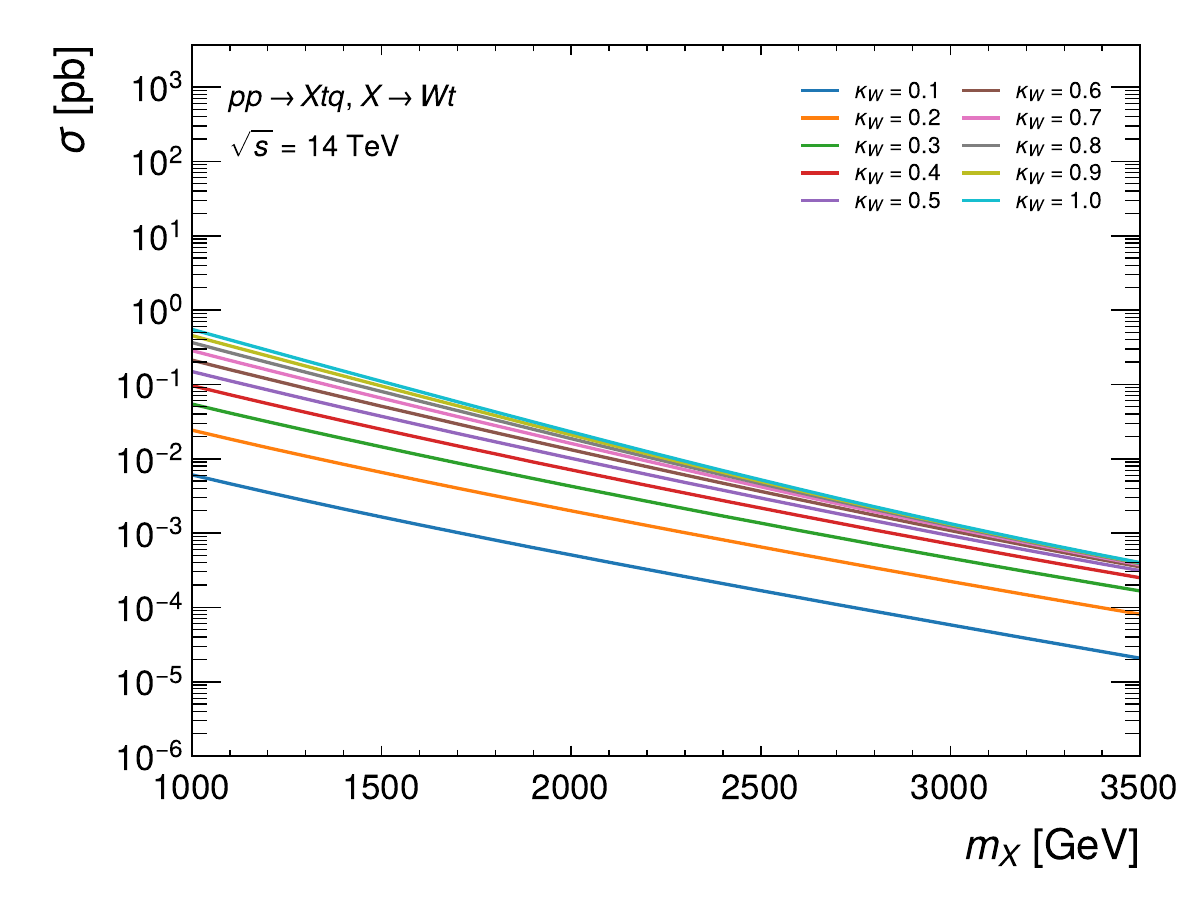}
\caption{Cross section of $pp \to X t q$ (charge conjugation included), $X \to W t$ at $\sqrt{s} = 14$~TeV as a function of $m_X$, for $\kappa_W = 0.1$--$1.0$.}
\label{fig:xsec}
\end{figure}

The cross section of the process is calculated at each of the 260 points with MadGraph5\_\allowbreak aMC@NLO at leading order, in the four-flavor scheme and with the four-flavor version of the NNPDF3.0 NLO parton distributions~\cite{NNPDF:2014otw}, through LHAPDF~6~\cite{Buckley:2014ana}. As seen in Fig.~\ref{fig:xsec}, the cross section falls rapidly with the mass: from 1000~GeV to 3500~GeV it decreases by a factor of about 290 at $\kappa_W = 0.1$ and by a factor of about 1370 at $\kappa_W = 1.0$. At fixed mass it increases with the coupling, but at large masses and couplings it stays clearly below the $\kappa_W^2$ scaling. The signal cross section used in the following sections is this cross section multiplied by $\mathrm{BR}(W \to \ell\nu)^2 = 0.2134^2$~\cite{ParticleDataGroup:2026mpi}.

\section{Event generation}
\label{sec:generation}

This section describes the choice of the signal points at which the simulation is performed and the generation of the signal and background samples.

\subsection{Signal grid and benchmark points}
\label{sec:benchmarks}

Event generation and detector simulation are performed at 24 of the 260 grid points: 20 training points and 4 validation points. The signal at the other 236 points is obtained by interpolation from the training points (Sec.~\ref{sec:interpolation}); the classifier is also trained only with the events of the training points. For this reason the training points have to represent every region of the plane, and the points are chosen with the design-of-experiments method, which aims to cover a parameter space evenly with a small number of points~\cite{Morris:1995}.

\begin{figure}[tb]
\centering
\includegraphics[width=\figw]{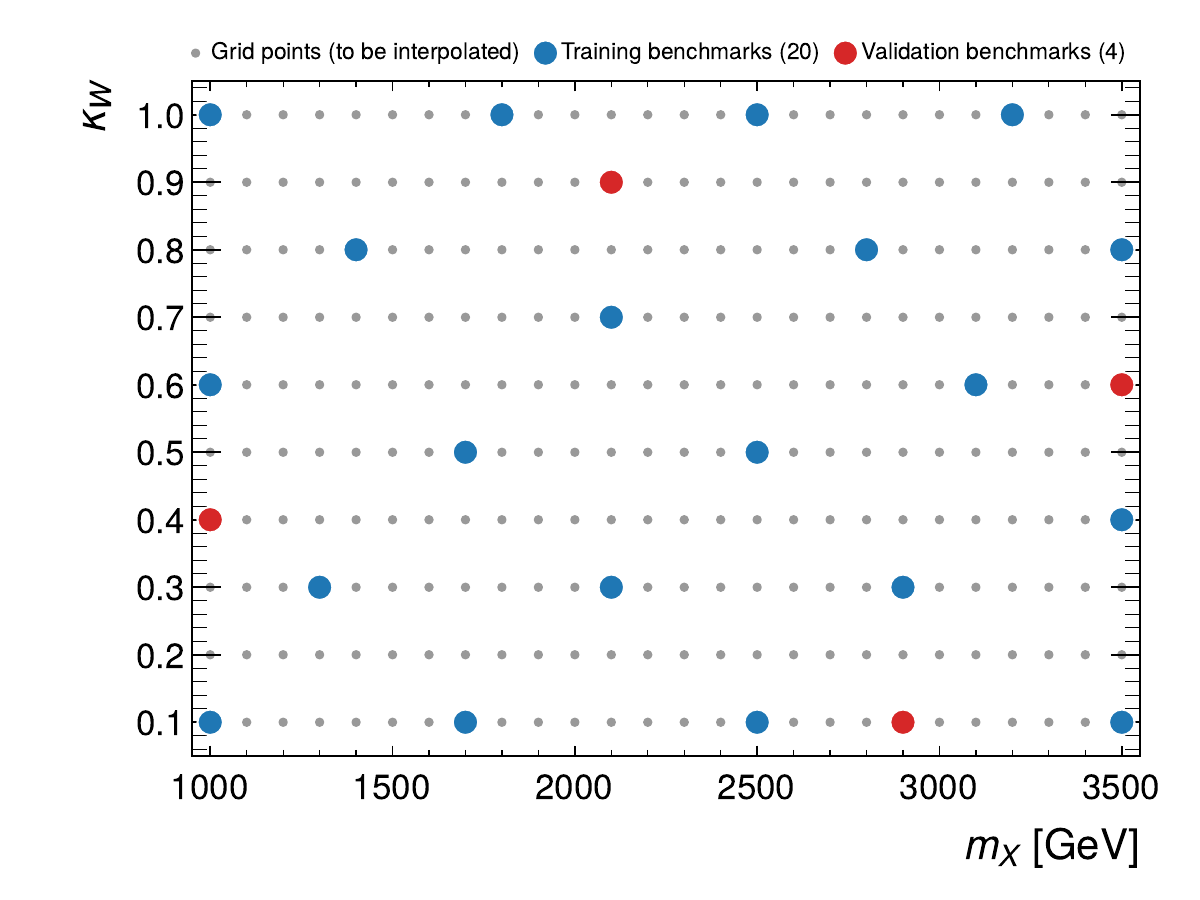}
\caption{The 260 grid points in the $(m_X, \kappa_W)$ plane: 20 training points (blue), 4 validation points (red), and the other 236 points whose signal is predicted by interpolation (gray).}
\label{fig:benchmarks}
\end{figure}

The training points are chosen with the design-of-experiments tool Mergen~\cite{Canbay:Mergen}. Five space-filling criteria are tried with three different optimizers. After the two parameters are scaled to the interval $[0,1]$, each design is evaluated with three measures: the largest distance from a point of the plane to the nearest design point, the smallest distance between the design points, and the largest absolute correlation between the two parameters. Among the designs that are Pareto-optimal with respect to these three measures, the one closest to the utopia point is taken~\cite{Lu:2011}. The chosen design comes from the optimization of the $\phi_p$ criterion of Morris and Mitchell~\cite{Morris:1995} with stochastic coordinate exchange~\cite{Kang:2019}. The four validation points are the set, among all sets of four points outside the design, for which the smallest distance to the design and to each other is the largest (maximin)~\cite{Morris:1995}. These points are not used in any training; they are used in testing the classifier and the interpolation, in choosing the size of the interpolation network, and in measuring the interpolation uncertainty (Secs.~\ref{sec:interpolation_method} and \ref{sec:likelihood}). The design covers the whole grid, including the region $\Gamma_X/m_X > 0.5$. The chosen points are shown in Fig.~\ref{fig:benchmarks}.

\subsection{Signal and background samples}
\label{sec:samples}

The signal events are generated at each of the 24 points with MadGraph5\_aMC@NLO, using the same model, flavor scheme and parton distributions as in the cross-section calculation; there are $10^{5}$ events at each point. The two $W$ bosons in the decay chain of $X$ are decayed into an electron or a muon in the generator. The cross section of the samples is 0.943--0.947 times the signal cross section of Sec.~\ref{sec:theory} because of the Breit--Wigner mass window applied to the decayed resonances; this difference is taken into account as part of the selection efficiency.

The background is modeled in seven categories and with 26 samples (Table~\ref{tab:backgrounds}) that cover the main processes considered in the ATLAS and CMS analyses searching for $X$ in the same-sign dilepton channel~\cite{ATLAS:2018alq,CMS:2018ubm}: $t\bar{t}$; $t\bar{t}W$, $t\bar{t}Z$, $t\bar{t}H$, $t\bar{t}WW$ and $t\bar{t}t\bar{t}$; $tZq$, $tWZ$ and $tHq$; $WZ$, $ZZ$ and same-sign $WWjj$; triboson; $VH$; $Z$+jets. The samples are generated in the five-flavor scheme and with the five-flavor version of the NNPDF3.0 NLO parton distributions. The top quarks and the $W$, $Z$ and $H$ bosons are decayed in the generator, and only the decay combinations that give at least two electrons or muons are kept. To cover the high transverse momentum region with sufficient statistics, the $t\bar{t}$ and $WZ$ events are generated in slices of $p_\mathrm{T}(t)$ and $p_\mathrm{T}(Z)$ and decayed with MadSpin~\cite{Artoisenet:2012st}; the $Z$+jets events are generated with up to two additional partons in slices of $H_\mathrm{T}$ and matched with the MLM method~\cite{Alwall:2007fs} ($x_\mathrm{qcut} = 30$~GeV).

In all samples the parton shower and hadronization are performed with Pythia~8~\cite{Bierlich:2022pfr} and the detector simulation with Delphes~\cite{deFavereau:2013fsa}, using the official HL-LHC card of Delphes (\texttt{delphes\_card\allowbreak\_HLLHC.tcl}). The signal and the background are normalized with leading-order cross sections.

\begin{table}[tb]
\caption{Background samples: the cross section given by Pythia (including the forced decays; after matching for $Z$+jets) and the number of generated events. The slices are ranges of $p_\mathrm{T}(t)$ for $t\bar{t}$, of $p_\mathrm{T}(Z)$ for $WZ$, and of the parton-level $H_\mathrm{T}$ for $Z$+jets. The $W^{\pm}W^{\pm}jj$ (EW) sample is generated with electroweak vertices only, and the (QCD) sample at the lowest electroweak order. The ``$+X$'' in the category names denotes other accompanying particles.}
\label{tab:backgrounds}
\footnotesize
\centering\begin{minipage}{\tabw}
\begin{ruledtabular}
\begin{tabular}{llrr}
Category & Sample & $\sigma$ [pb] & Events \\
\hline
$t\bar{t}$ & 0--600 GeV & 26.61 & $10^{6}$ \\
 & 600--1200 GeV & 0.02902 & $10^{6}$ \\
 & $>1200$ GeV & $3.555 \times 10^{-4}$ & $10^{6}$ \\
$t\bar{t}+X$ & $t\bar{t}W$ & 0.03773 & $10^{6}$ \\
 & $t\bar{t}Z$ & 0.05765 & $10^{6}$ \\
 & $t\bar{t}H$ & 0.02585 & $10^{6}$ \\
 & $t\bar{t}WW$ & $1.688 \times 10^{-3}$ & $10^{6}$ \\
 & $t\bar{t}t\bar{t}$ & $1.158 \times 10^{-3}$ & $10^{6}$ \\
Single top $+X$ & $tZq$ & 0.05855 & $10^{6}$ \\
 & $tWZ$ & 0.01279 & $10^{6}$ \\
 & $tHq$ & $1.899 \times 10^{-3}$ & $10^{6}$ \\
Diboson & $WZ$, 0--600 GeV & 1.822 & $10^{6}$ \\
 & $WZ$, 600--1200 GeV & $2.320 \times 10^{-4}$ & $10^{6}$ \\
 & $WZ$, $>1200$ GeV & $4.041 \times 10^{-6}$ & $10^{6}$ \\
 & $ZZ$ & 1.447 & $10^{6}$ \\
 & $W^{\pm}W^{\pm}jj$ (EW) & 0.01515 & $10^{6}$ \\
 & $W^{\pm}W^{\pm}jj$ (QCD) & 0.01384 & $10^{6}$ \\
Triboson & $WWW$ & 0.01513 & $10^{6}$ \\
 & $WWZ$ & 0.01049 & $10^{6}$ \\
 & $WZZ$ & $3.635 \times 10^{-3}$ & $10^{6}$ \\
 & $ZZZ$ & $2.022 \times 10^{-3}$ & $10^{6}$ \\
$VH$ & $WH$ & 0.03166 & $10^{6}$ \\
 & $ZH$ & 0.04469 & $10^{6}$ \\
$Z$+jets & 0--600 GeV & $3.430 \times 10^{3}$ & 796\,814 \\
 & 600--1200 GeV & 0.7959 & 838\,307 \\
 & $>1200$ GeV & 0.05493 & 939\,845 \\
\end{tabular}
\end{ruledtabular}
\end{minipage}
\end{table}
\section{Event selection}
\label{sec:selection}

The object definitions and the event selection are given in Table~\ref{tab:selection}. Forward jets are searched for in the region $\lvert\eta\rvert > 2.5$, over the whole calorimeter coverage. The lepton identification and isolation efficiencies, the $b$ tagging and the removal of the lepton-jet overlap are as in the Delphes HL-LHC card. The base cuts are the requirements of exactly two same-sign leptons, at least one $b$ jet and at least one forward jet.

The background consists of the simulated processes of Table~\ref{tab:backgrounds} and of events in which the electron charge is mismeasured. Since the lepton charge is always measured correctly in the simulation, the charge-misidentification component is estimated separately with the ATLAS method~\cite{ATLAS:2018alq}: opposite-sign $ee$ and $e\mu$ events that satisfy all the other requirements are weighted with the probability that the pair is measured as same-sign~\cite{ATLAS:2019jvq},
\begin{equation}
P_{\mathrm{OS}\to\mathrm{SS}} = (1 - \epsilon_1)\,\epsilon_2 + (1 - \epsilon_2)\,\epsilon_1.
\label{eq:pss}
\end{equation}
Here $\epsilon_i$ is the probability that the charge of the $i$th lepton is mismeasured; for muons this probability is negligible~\cite{ATLAS:2018alq} and is set to zero. The electron probabilities are taken, according to the $\lvert\eta\rvert$ value of the electron, from the curve given by ATLAS for the HL-LHC inner tracker in $Z \to ee$ events ($E_\mathrm{T} > 25$~GeV)~\cite{ATLAS:2019xli} (Table~\ref{tab:chargeflip}).

\begin{table}[tb]
\caption{Object definitions and event selection.}
\label{tab:selection}
\footnotesize
\centering\begin{minipage}{\tabw}
\begin{ruledtabular}
\begin{tabular}{ll}
\multicolumn{2}{l}{Objects} \\
\hline
Electron, muon & $p_\mathrm{T} > 25$~GeV, $\lvert\eta\rvert < 2.5$ \\
$b$ jet & $b$-tagged, $p_\mathrm{T} > 30$~GeV, $\lvert\eta\rvert < 2.5$ \\
Forward jet & $p_\mathrm{T} > 30$~GeV, $\lvert\eta\rvert > 2.5$ \\
\hline
\multicolumn{2}{l}{Event selection} \\
\hline
Leptons & exactly 2, same-sign \\
Jets & $\ge 1$ $b$ jet, $\ge 1$ forward jet \\
Preselection & $p_\mathrm{T}^{\mathrm{miss}} > 30$~GeV, $m_{\ell\ell} > 115$~GeV \\
\end{tabular}
\end{ruledtabular}
\end{minipage}
\end{table}

\begin{table}[tb]
\caption{Probability that the electron charge is mismeasured, in ranges of $\lvert\eta\rvert$~\cite{ATLAS:2019xli}.}
\label{tab:chargeflip}
\footnotesize
\centering\begin{minipage}{\tabw}
\begin{ruledtabular}
\begin{tabular}{lr}
$\lvert\eta\rvert$ range & Probability \\
\hline
0--0.8 & $3.84 \times 10^{-4}$ \\
0.8--1.37 & $1.45 \times 10^{-3}$ \\
1.37--1.52 & $1.80 \times 10^{-3}$ \\
1.52--2.4 & $1.10 \times 10^{-2}$ \\
2.4--2.5 & $1.67 \times 10^{-2}$ \\
\end{tabular}
\end{ruledtabular}
\end{minipage}
\end{table}

\begin{figure*}[tb]
\centering
\includegraphics[width=0.49\textwidth]{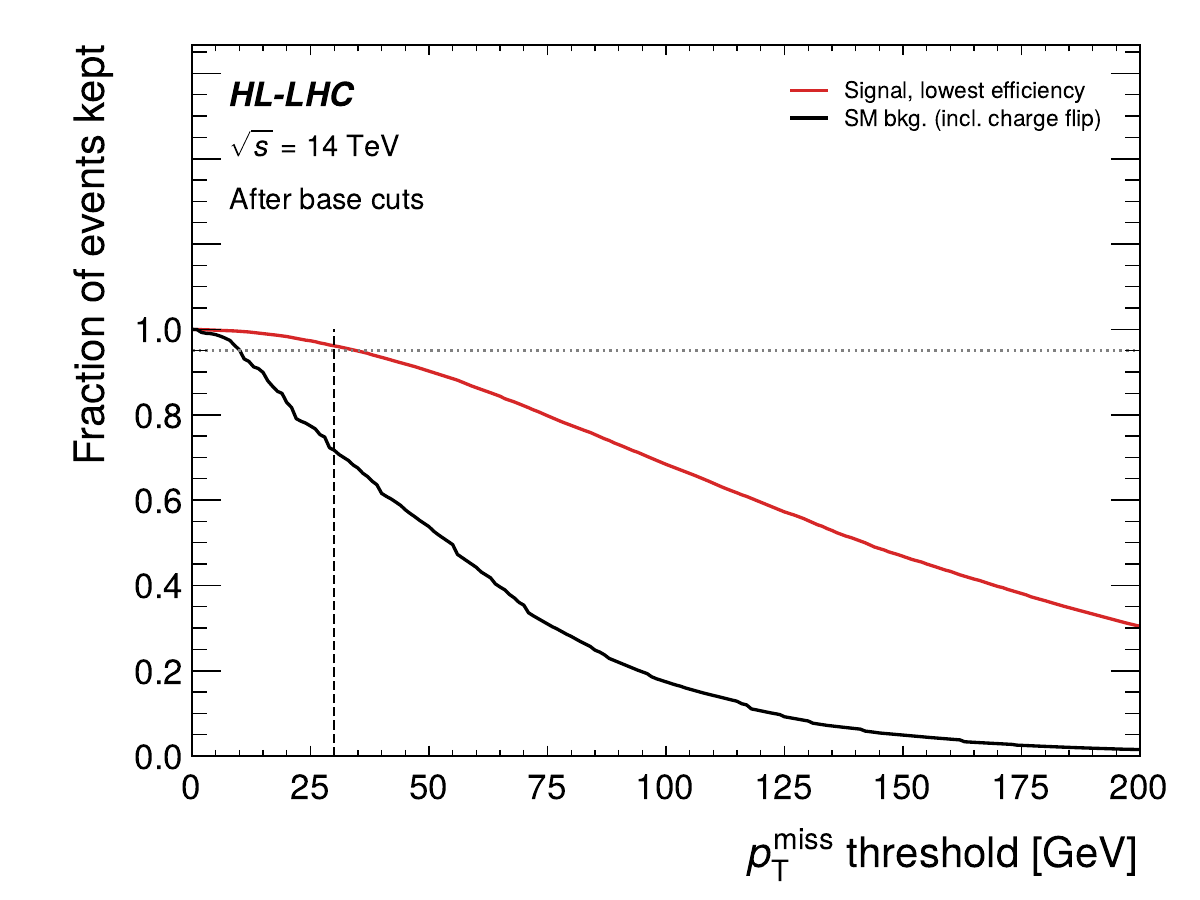}\hfill
\includegraphics[width=0.49\textwidth]{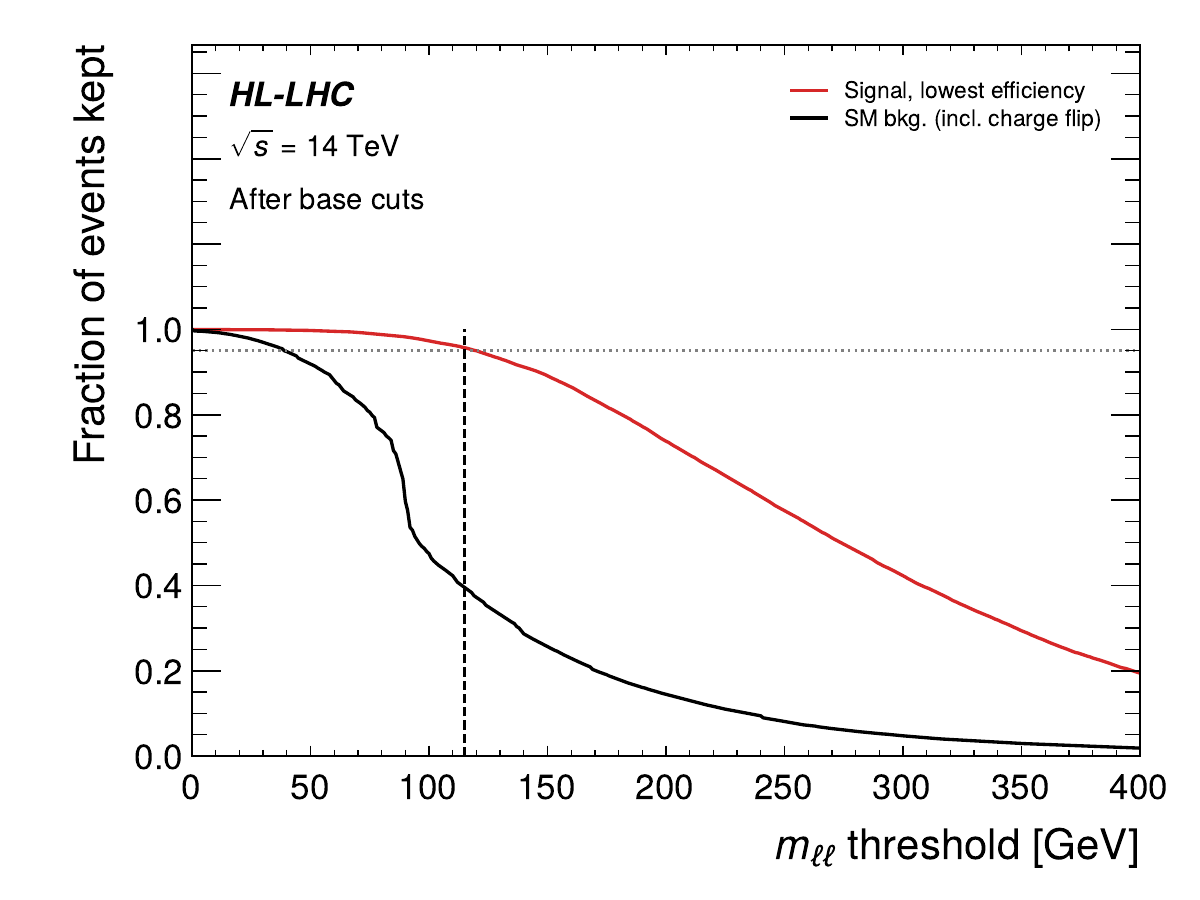}\\
\makebox[0.49\textwidth]{(a)}\hfill\makebox[0.49\textwidth]{(b)}
\caption{Fraction of events kept as a function of the threshold on (a) $p_\mathrm{T}^{\mathrm{miss}}$ and (b) $m_{\ell\ell}$ after the base cuts: the signal with the lowest efficiency among the training points (red) and the total background (including charge misidentification; black). The dotted horizontal line shows 95\% and the dashed vertical line shows the chosen threshold.}
\label{fig:presel}
\end{figure*}

After the base cuts, lower limits are placed on the magnitude of the missing transverse momentum ($p_\mathrm{T}^{\mathrm{miss}}$) and on the invariant mass of the two leptons ($m_{\ell\ell}$). Since the separation of the signal and the background is left to the classifier of Sec.~\ref{sec:discrimination}, the thresholds are determined by looking only at the signal: each variable is scanned separately in steps of 1~GeV, and the largest multiple of 5~GeV that keeps at least 95\% of the signal after the base cuts at every training point is taken. In this way $p_\mathrm{T}^{\mathrm{miss}} > 30$~GeV and $m_{\ell\ell} > 115$~GeV are chosen (Fig.~\ref{fig:presel}). The $Z$ peak in the $m_{\ell\ell}$ distribution of the background is left out by this cut. The two cuts together keep 92.0--98.5\% of the signal while removing 66\% of the background. In Fig.~\ref{fig:inputs} and Table~\ref{tab:cutflow}, five signal points are shown to represent the behavior over the whole plane: the four corners of the training points and the one closest to the center, namely (1000~GeV, 0.1), (1000~GeV, 1.0), (3500~GeV, 0.1), (3500~GeV, 0.8) and (2500~GeV, 0.5).

The cut flow is given in Table~\ref{tab:cutflow}. After the preselection, $7.84 \times 10^{3}$ background events are expected at 3~ab$^{-1}$; $4.81 \times 10^{3}$ of these come from the charge-misidentification estimate. In the last row of the table the Monte Carlo (MC) statistical uncertainty is 7.0\% for the simulated background, 1.3\% for the charge-misidentification estimate, 2.8\% for the total background, and at most 1.1\% for the signal.

\begin{table*}[tb]
\caption{Cut flow: the expected number of events at 3~ab$^{-1}$, with three significant digits. The background is given as the simulated component, the charge-misidentification estimate and the total. The signal columns cover the events in which the two $W$ bosons in the decay chain of $X$ decay into an electron or a muon, and the background columns cover the events that contain at least two electrons or muons at generator level; the first row of the signal is calculated from the cross section of the samples (Sec.~\ref{sec:samples}).}
\label{tab:cutflow}
\widetabfont
\begin{ruledtabular}
\begin{tabular}{lrrrrrrrr}
 & \multicolumn{3}{c}{Background} & \multicolumn{5}{c}{Signal, $(m_X\ [\mathrm{GeV}], \kappa_W)$} \\
Cut & Simulated & Charge misid. & Total & (1000, 0.1) & (1000, 1.0) & (2500, 0.5) & (3500, 0.1) & (3500, 0.8) \\
\hline
Generated & $1.04 \times 10^{10}$ & -- & $1.04 \times 10^{10}$ & 782 & $7.08 \times 10^{4}$ & 381 & 2.68 & 50.0 \\
Exactly 2 leptons & $2.57 \times 10^{9}$ & -- & $2.57 \times 10^{9}$ & 309 & $2.76 \times 10^{4}$ & 123 & 0.666 & 15.1 \\
Same sign & $4.02 \times 10^{5}$ & $7.30 \times 10^{6}$ & $7.70 \times 10^{6}$ & 260 & $2.30 \times 10^{4}$ & 95.4 & 0.451 & 11.4 \\
$\ge 1$ $b$ jet & $3.30 \times 10^{4}$ & $9.56 \times 10^{4}$ & $1.29 \times 10^{5}$ & 220 & $1.95 \times 10^{4}$ & 78.4 & 0.359 & 9.32 \\
$\ge 1$ forward jet & $7.47 \times 10^{3}$ & $1.58 \times 10^{4}$ & $2.33 \times 10^{4}$ & 141 & $1.26 \times 10^{4}$ & 52.2 & 0.235 & 6.14 \\
$p_\mathrm{T}^{\mathrm{miss}} > 30$~GeV & $6.27 \times 10^{3}$ & $1.04 \times 10^{4}$ & $1.67 \times 10^{4}$ & 135 & $1.22 \times 10^{4}$ & 51.3 & 0.232 & 6.04 \\
$m_{\ell\ell} > 115$~GeV & $3.02 \times 10^{3}$ & $4.81 \times 10^{3}$ & $7.84 \times 10^{3}$ & 129 & $1.17 \times 10^{4}$ & 50.8 & 0.231 & 5.97 \\
\end{tabular}
\end{ruledtabular}
\end{table*}
\section{Signal-background discrimination}
\label{sec:discrimination}

The signal and the background are separated with a single parametrized neural network~\cite{Baldi:2016fzo} that takes $m_X$ and $\kappa_W$ as inputs together with the kinematic variables. The network is trained with the events of the 20 training points together; since its output varies smoothly with the parameters, it is used at every point of the plane, including the points where no simulation was performed~\cite{Baldi:2016fzo}. In the training, the parameters of one of the 20 training points are assigned randomly to the background events, and this assignment is renewed at every epoch~\cite{Anzalone:2022hrt}; in the evaluation, the background is scored at each point with the parameters of that point.

\begin{figure*}[tb]
\centering
\includegraphics[width=0.49\textwidth]{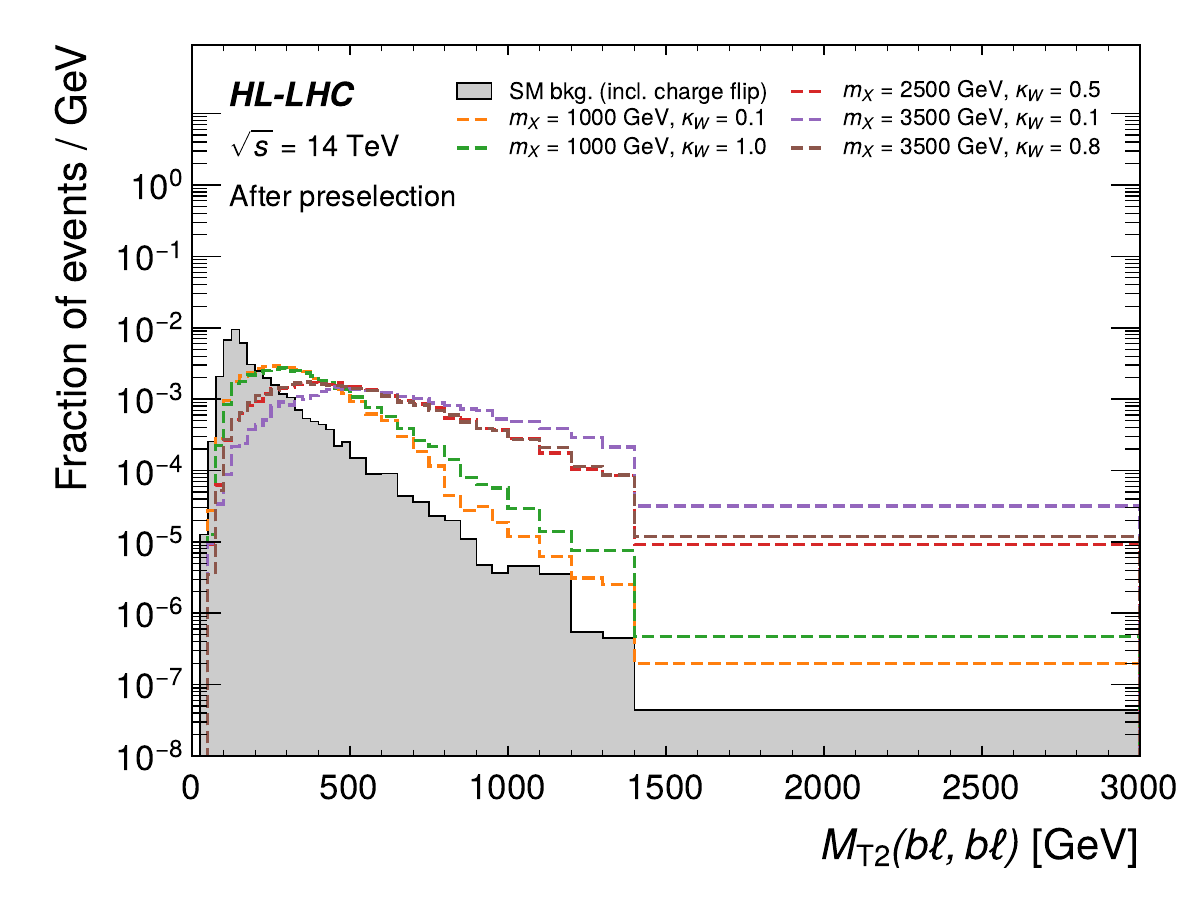}\hfill
\includegraphics[width=0.49\textwidth]{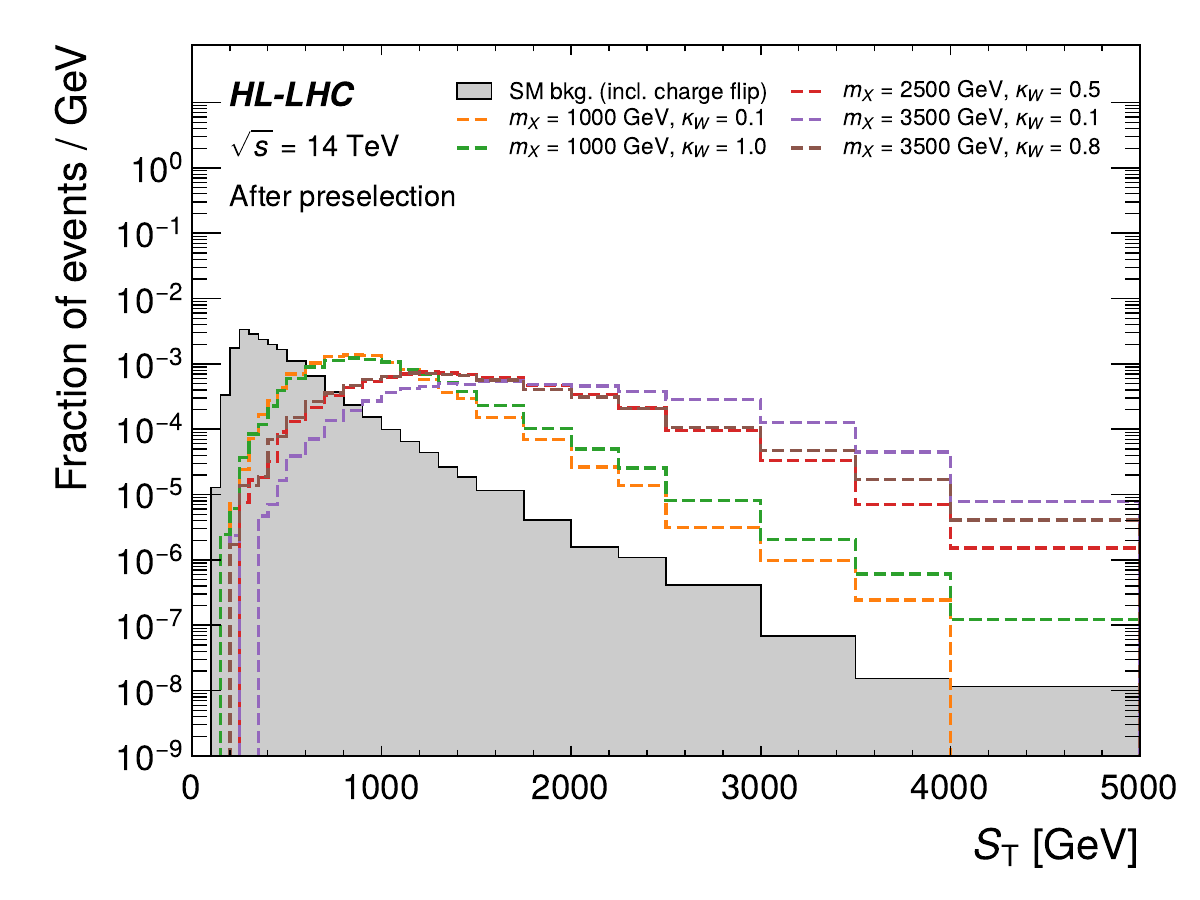}\\
\makebox[0.49\textwidth]{(a)}\hfill\makebox[0.49\textwidth]{(b)}
\caption{Distributions of (a) $M_{\mathrm{T2}}(b\ell, b\ell)$ and (b) $S_\mathrm{T}$ after the preselection: the total background (including charge misidentification) and the five signal points, normalized to unit area; the bin widths are variable.}
\label{fig:inputs}
\end{figure*}

For every event that passes the preselection, 48 inputs are calculated. These are the kinematics of the leading jet, the leading $b$ jet, the leading forward jet and the two leptons, $p_\mathrm{T}^{\mathrm{miss}}$, the jet multiplicities, the lepton flavors and the high-level variables: invariant and transverse masses, $H_\mathrm{T}$, $H_\mathrm{T}^{\mathrm{lep}}$, $S_\mathrm{T}$ and angular distances. Central jets are the jets in the region $\lvert\eta\rvert < 2.5$, whether $b$-tagged or not. The scalar sums are defined as
\begin{equation}
\ifwideeq
H_\mathrm{T} = \sum_{j} p_\mathrm{T}(j), \quad
H_\mathrm{T}^{\mathrm{lep}} = H_\mathrm{T} + p_\mathrm{T}(\ell_1) + p_\mathrm{T}(\ell_2), \quad
S_\mathrm{T} = H_\mathrm{T}^{\mathrm{lep}} + p_\mathrm{T}^{\mathrm{miss}},
\else
\begin{aligned}
H_\mathrm{T} &= \sum_{j} p_\mathrm{T}(j), \\
H_\mathrm{T}^{\mathrm{lep}} &= H_\mathrm{T} + p_\mathrm{T}(\ell_1) + p_\mathrm{T}(\ell_2), \\
S_\mathrm{T} &= H_\mathrm{T}^{\mathrm{lep}} + p_\mathrm{T}^{\mathrm{miss}},
\end{aligned}
\fi
\label{eq:sums}
\end{equation}
where the sum runs over the central jets and $\ell_1$ and $\ell_2$ are the leptons ordered in $p_\mathrm{T}$. These sums measure the energy scale of the event, which increases with the mass of $X$ (Fig.~\ref{fig:inputs}). The transverse mass of a visible system and an invisible transverse momentum is defined, for a massless invisible particle, as
\begin{equation}
\ifwideeq
M_\mathrm{T}^{2} = \left(E_\mathrm{T}^{\mathrm{vis}} + \lvert\vec{p}_\mathrm{T}^{\,\mathrm{inv}}\rvert\right)^{2} - \left\lvert\vec{p}_\mathrm{T}^{\,\mathrm{vis}} + \vec{p}_\mathrm{T}^{\,\mathrm{inv}}\right\rvert^{2}, \quad
E_\mathrm{T}^{\mathrm{vis}} = \sqrt{m_\mathrm{vis}^{2} + \lvert\vec{p}_\mathrm{T}^{\,\mathrm{vis}}\rvert^{2}},
\else
\begin{aligned}
M_\mathrm{T}^{2} &= \left(E_\mathrm{T}^{\mathrm{vis}} + \lvert\vec{p}_\mathrm{T}^{\,\mathrm{inv}}\rvert\right)^{2} - \left\lvert\vec{p}_\mathrm{T}^{\,\mathrm{vis}} + \vec{p}_\mathrm{T}^{\,\mathrm{inv}}\right\rvert^{2}, \\
E_\mathrm{T}^{\mathrm{vis}} &= \sqrt{m_\mathrm{vis}^{2} + \lvert\vec{p}_\mathrm{T}^{\,\mathrm{vis}}\rvert^{2}},
\end{aligned}
\fi
\label{eq:mt}
\end{equation}
where $m_\mathrm{vis}$ and $\vec{p}_\mathrm{T}^{\,\mathrm{vis}}$ are the invariant mass and the transverse momentum of the visible system. $M_\mathrm{T}(b\ell_1\ell_2)$ is the transverse mass of the system formed by the leading $b$ jet and the two leptons, and the missing transverse momentum. When the $b$ jet, the two leptons and the missing transverse momentum come from the decay of $X$, this variable does not exceed the mass of the decaying $X$. The transverse momenta, energies, masses and the sums $H_\mathrm{T}$, $H_\mathrm{T}^{\mathrm{lep}}$ and $S_\mathrm{T}$ are used as their logarithms, and the azimuthal angles as their cosines and sines relative to the leading $b$ jet. One of the inputs is the variable $M_{\mathrm{T2}}(b\ell, b\ell)$, which targets dileptonic $t\bar{t}$ events~\cite{Lester:1999tx,CMS:2017jrd},
\begin{equation}
\ifwideeq
M_{\mathrm{T2}}(b\ell, b\ell) = \min_{\vec{p}_{\mathrm{T},1}^{\,\mathrm{miss}} + \vec{p}_{\mathrm{T},2}^{\,\mathrm{miss}} = \vec{p}_\mathrm{T}^{\,\mathrm{miss}}} \max\bigl[ M_\mathrm{T}(j_1\ell, \vec{p}_{\mathrm{T},1}^{\,\mathrm{miss}}), M_\mathrm{T}(j_2\ell', \vec{p}_{\mathrm{T},2}^{\,\mathrm{miss}}) \bigr],
\else
\begin{aligned}
M_{\mathrm{T2}}(b\ell, b\ell) = \min_{\vec{p}_{\mathrm{T},1}^{\,\mathrm{miss}} + \vec{p}_{\mathrm{T},2}^{\,\mathrm{miss}} = \vec{p}_\mathrm{T}^{\,\mathrm{miss}}} \max\bigl[ & M_\mathrm{T}(j_1\ell, \vec{p}_{\mathrm{T},1}^{\,\mathrm{miss}}), \\
& M_\mathrm{T}(j_2\ell', \vec{p}_{\mathrm{T},2}^{\,\mathrm{miss}}) \bigr],
\end{aligned}
\fi
\label{eq:mt2}
\end{equation}
where $j_1$ and $j_2$ are the two jets and $\ell$ and $\ell'$ are the leptons paired with them. For dileptonic $t\bar{t}$ events this variable has an endpoint at the top quark mass~\cite{CMS:2017jrd}, whereas the signal extends to larger values (Fig.~\ref{fig:inputs}). For this variable the two leading $b$ jets are taken as the jets, or, if there is no second $b$ jet, the leading $b$ jet and the leading non-$b$-tagged central jet; of the two lepton-jet pairings, the one with the smaller maximum lepton-jet mass is used, and the invisible particles are taken to be massless~\cite{CMS:2017jrd}; the variable is calculated with the algorithm of Lester and Nachman~\cite{Lester:2014yga}. In events without a second central jet the variable is undefined, and this case is flagged with a binary input. The distributions after the preselection of the two most discriminating inputs (Table~\ref{tab:inputs}), $M_{\mathrm{T2}}(b\ell, b\ell)$ and $S_\mathrm{T}$, are shown in Fig.~\ref{fig:inputs}.

The network consists of fully connected layers with ReLU activation; each hidden layer is followed by a dropout layer, and the output is a sigmoid function. The binary cross-entropy loss is minimized with Adam; the batch size is 1024. The background events are weighted with their cross sections; the total weights of the signal points are made equal to each other, and the total weight of the signal is made equal to that of the background. The background in the training contains the simulated events and the events of the charge-misidentification estimate. In the training the absolute value of the MC weights is used; the events enter the templates with their signed weights. The events are split randomly into two halves (A and B). The network trained on one half scores the other half, so that the score of every event that enters the templates comes from a network that has not seen that event. 10\% of each half is set aside for early stopping; if the loss on this sample does not improve for 15 epochs the training is stopped (at most 200 epochs), and the weights of the best epoch are taken. The networks are built with PyTorch~\cite{Paszke:2019xhz}.

The input selection and the hyperparameters are determined only on half A, with five-fold cross-validation. The performance of a setting is measured by the average, over the 20 training points, of the area (AUC) under the receiver operating characteristic (ROC) curve of the signal of a point against the background scored at the same point. First, a backward elimination is performed with a fixed network ($2 \times 64$): in each round the input with the smallest permutation importance is removed, and this continues until the drop in the average AUC relative to the initial round exceeds two standard errors of the paired difference over the folds. Of the 48 inputs, 20 are removed without a significant loss of AUC. The remaining 28 inputs (in addition to $m_X$ and $\kappa_W$) are given with their importances in Table~\ref{tab:inputs}. The hyperparameters are chosen with these inputs, in a Bayesian search performed with Optuna~\cite{Akiba:2019lwq}. The search, performed with the tree-structured Parzen estimator, covers 1--6 hidden layers of the same width, 33--100 nodes per layer, a dropout rate of 0--0.2 in steps of 0.05, and a learning rate of $10^{-4}$--$10^{-1}$. The best of the 113 completed trials is a single hidden layer of 87 nodes, a dropout rate of 0.1 and a learning rate of 0.0020, and its average AUC is $0.9867 \pm 0.0005$. Finally, two networks are trained with this setting on halves A and B.

\begin{table}[tb]
\caption{The 28 inputs of the classifier and their permutation importances (the drop in the average AUC when the values of the input are shuffled; with the elimination network, in the last round). $\ell_1$ and $\ell_2$ are the leptons ordered in $p_\mathrm{T}$, $b$ is the leading $b$ jet, and $j^{\mathrm{non}\text{-}b}$ is the leading non-$b$-tagged central jet; the transverse momenta, energies, masses and the sums $H_\mathrm{T}$, $H_\mathrm{T}^{\mathrm{lep}}$ and $S_\mathrm{T}$ are used as their logarithms.}
\label{tab:inputs}
\footnotesize
\centering\begin{minipage}{\tabw}
\begin{ruledtabular}
\begin{tabular}{lr}
Input & Importance \\
\hline
$M_{\mathrm{T2}}(b\ell, b\ell)$ & 0.0357 \\
$S_\mathrm{T}$ & 0.0214 \\
Number of jets ($p_\mathrm{T} > 30$~GeV) & 0.0158 \\
$M_{\mathrm{T2}}(b\ell, b\ell)$ defined (flag) & 0.0089 \\
$p_\mathrm{T}(\ell_1)$ & 0.0058 \\
$m(\ell_1 \ell_2 b)$ & 0.0042 \\
Number of central jets & 0.0040 \\
$M_\mathrm{T}(b \ell_1 \ell_2)$ & 0.0027 \\
$\Delta\phi(\ell_1, \ell_2)$ & 0.0025 \\
$m(\ell_2 b)$ & 0.0025 \\
$\eta$ (forward jet) & 0.0024 \\
$E(\ell_1 \ell_2 b)$ & 0.0024 \\
$p_\mathrm{T}^{\mathrm{miss}}$ & 0.0024 \\
$\eta(\ell_1)$ & 0.0024 \\
$\Delta R(\ell_1, \ell_2)$ & 0.0023 \\
$\Delta R(\ell_1, b)$ & 0.0021 \\
$\lvert\Delta\eta(\text{forward jet}, \ell\ell)\rvert$ & 0.0019 \\
$p_\mathrm{T}(j^{\mathrm{non}\text{-}b})$ & 0.0018 \\
$j^{\mathrm{non}\text{-}b}$ present (flag) & 0.0018 \\
$H_\mathrm{T}^{\mathrm{lep}}$ & 0.0014 \\
$\cos\Delta\phi(\ell_2, b)$ & 0.0014 \\
$H_\mathrm{T}$ & 0.0013 \\
$\eta(\ell_2)$ & 0.0012 \\
$m(\ell_1 b)$ & 0.0012 \\
$p_\mathrm{T}(b)$ & 0.0010 \\
$\Delta\phi(\vec{p}_\mathrm{T}^{\,\mathrm{miss}}, \ell_1)$ & 0.0010 \\
$\Delta R(\ell_2, b)$ & 0.0009 \\
$\ell_1$ is a muon (flag) & 0.0007 \\
\end{tabular}
\end{ruledtabular}
\end{minipage}
\end{table}

Overtraining is checked by comparing the score distributions of the events seen and not seen in the training with the Kolmogorov--Smirnov (KS) test. For the signal the KS probabilities are 0.37 and 0.78 for networks A and B; the fractions of signal with a score above 0.6 and above 0.9 differ by at most 0.08 percentage points between seen and unseen events. For the background the weight fraction with a score above 0.6 is 3.8\% in the training events, and 4.2\% (A) and 4.7\% (B) in the unseen events. The templates are built only from unseen events.

\begin{figure}[tb]
\centering
\includegraphics[width=\figw]{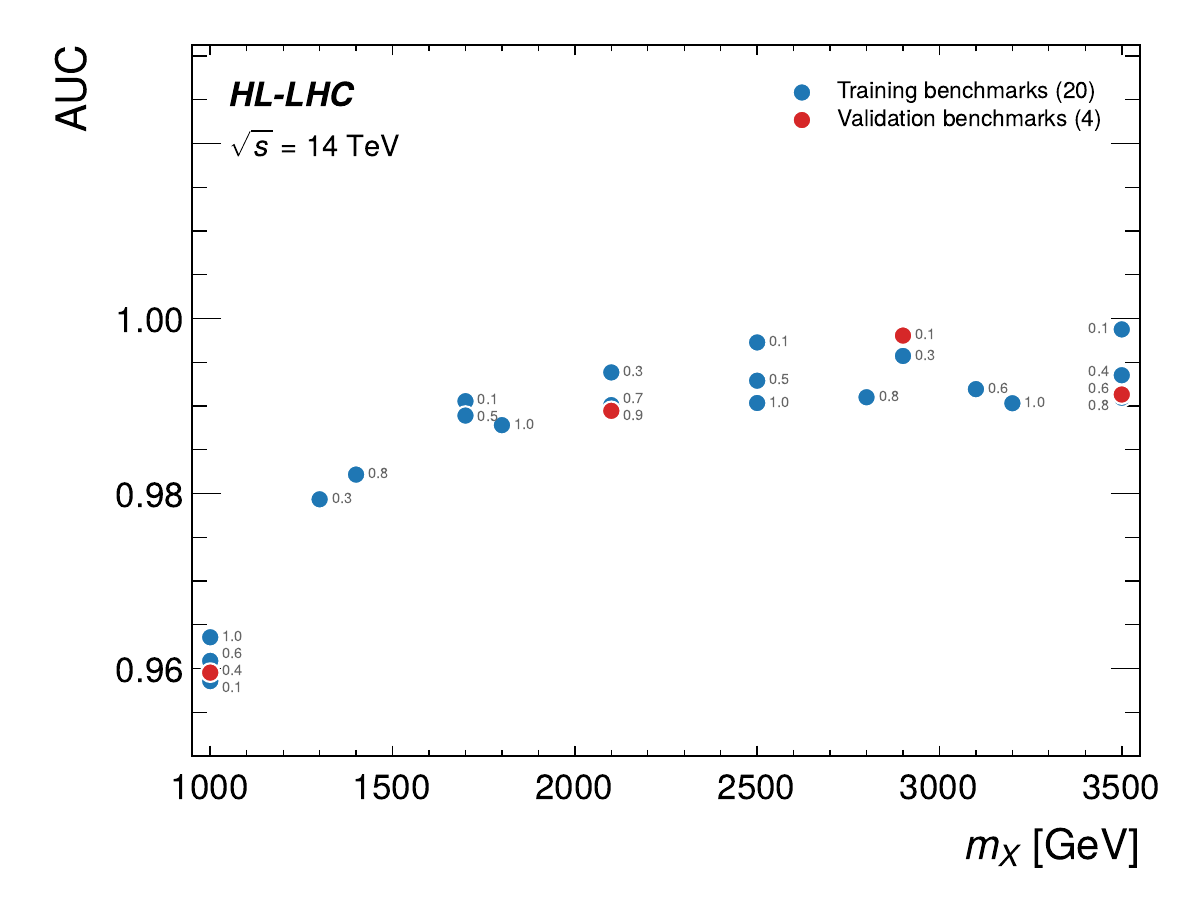}
\caption{AUC calculated with unseen events at the 20 training (blue) and 4 validation (red) points. The numbers next to the points are the $\kappa_W$ values.}
\label{fig:auc}
\end{figure}

The AUC calculated with unseen events ranges from 0.959 at the point (1000~GeV, 0.1) to 0.999 at the point (3500~GeV, 0.1) (Fig.~\ref{fig:auc}). At the four validation points, which are not used in the training of the classifier, in the input selection or in the hyperparameter selection, the AUC is 0.960, 0.989, 0.998 and 0.991; at these points, on which it was not trained, the network shows the same level of separation power as at the neighboring training points.

The bin width of the network output histograms is determined with Knuth's rule~\cite{Knuth:2006bw}: the largest number of bins given by the rule for the signal scores at the training points (1476) is rounded up to a multiple of 100, and 1500 bins of equal width are used. These fine bins are used directly in the interpolation of Sec.~\ref{sec:interpolation}, and are merged for each point in Sec.~\ref{sec:statistics}.
\section{Signal interpolation}
\label{sec:interpolation}

The statistical analysis requires the signal and background histograms of the network output at every grid point. The background histogram is obtained directly at all 260 points: the same background events are scored at each point with the parameters of that point. The signal histogram exists only at the 24 points where the simulation was performed; at the other 236 points it is predicted with a model fitted to the 20 training points.

\subsection{Method}
\label{sec:interpolation_method}

The model factorizes the signal histogram into three factors: the cross section, known from the calculation, and the selection efficiency and the histogram shape, learned with neural networks. The content of bin $i$ at a point is written as
\begin{equation}
y_i(m_X, \kappa_W) = \sigma L \, a(m_X, \kappa_W) \, p_i(m_X, \kappa_W).
\label{eq:factorised}
\end{equation}
Here $\sigma L$ is the product of the signal cross section of Sec.~\ref{sec:theory} and $L = 3$~ab$^{-1}$, and it is known at every point. $a$ is the ratio of the number of events that enter the histogram to $\sigma L$, that is, the selection efficiency (including the effect of the Breit--Wigner mass window of Sec.~\ref{sec:samples}), and it is modeled with a neural network that is a function of $\ln\kappa_W$ and $\ln(m_X/1000~\mathrm{GeV})$. $p_i$ is the shape of the histogram; it is modeled with a second network that is a function of the two parameters and the bin center, and it is normalized to one over the bins at every point.

The two networks are fitted together to the 1500 fine bins of the 20 training points (first with Adam, then with L-BFGS). The loss function is the binned Poisson likelihood written for weighted events~\cite{Baker:1983tu,Bohm:2013gla},
\begin{equation}
-2\ln L = 2\sum_{i}\left[\frac{y_i}{w_i} - \frac{n_i}{w_i}\ln\frac{y_i}{w_i}\right]
\label{eq:loss}
\end{equation}
up to a constant. Here $y_i$ is the prediction of Eq.~(\ref{eq:factorised}), $n_i$ is the content of the simulation in bin $i$, $v_i$ is the sum of the squared weights and $w_i = v_i/n_i$, so that each bin enters with the effective number of events $n_i/w_i = n_i^{2}/v_i$. This choice was made because most of the fine bins contain only a few events. Nine network sizes (2, 3 or 4 hidden layers of 32, 64 or 128 nodes) are each trained with ten different initial seeds, and the prediction of a size is the average of the ten networks. The size is chosen according to the agreement of the predicted shape with the simulation at the four validation points. For five of the nine sizes the shapes agree with the simulation within the MC statistics in the fine bins; among these, $2 \times 32$, which gives the smallest $\chi^{2}$ [Eq.~(\ref{eq:chi2})], is chosen.

\subsection{Validation}
\label{sec:interpolation_validation}

\begin{figure*}[tb]
\centering
\includegraphics[width=0.49\textwidth]{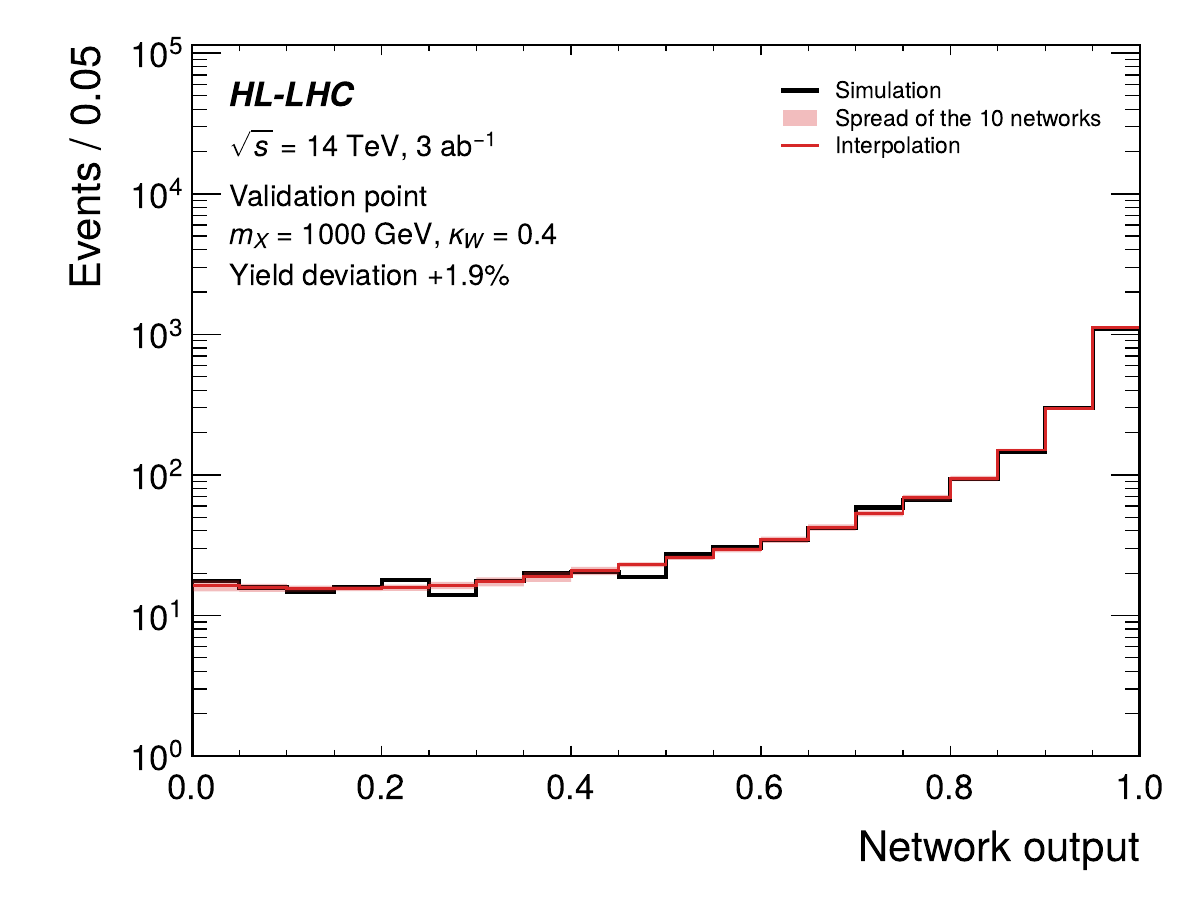}\hfill
\includegraphics[width=0.49\textwidth]{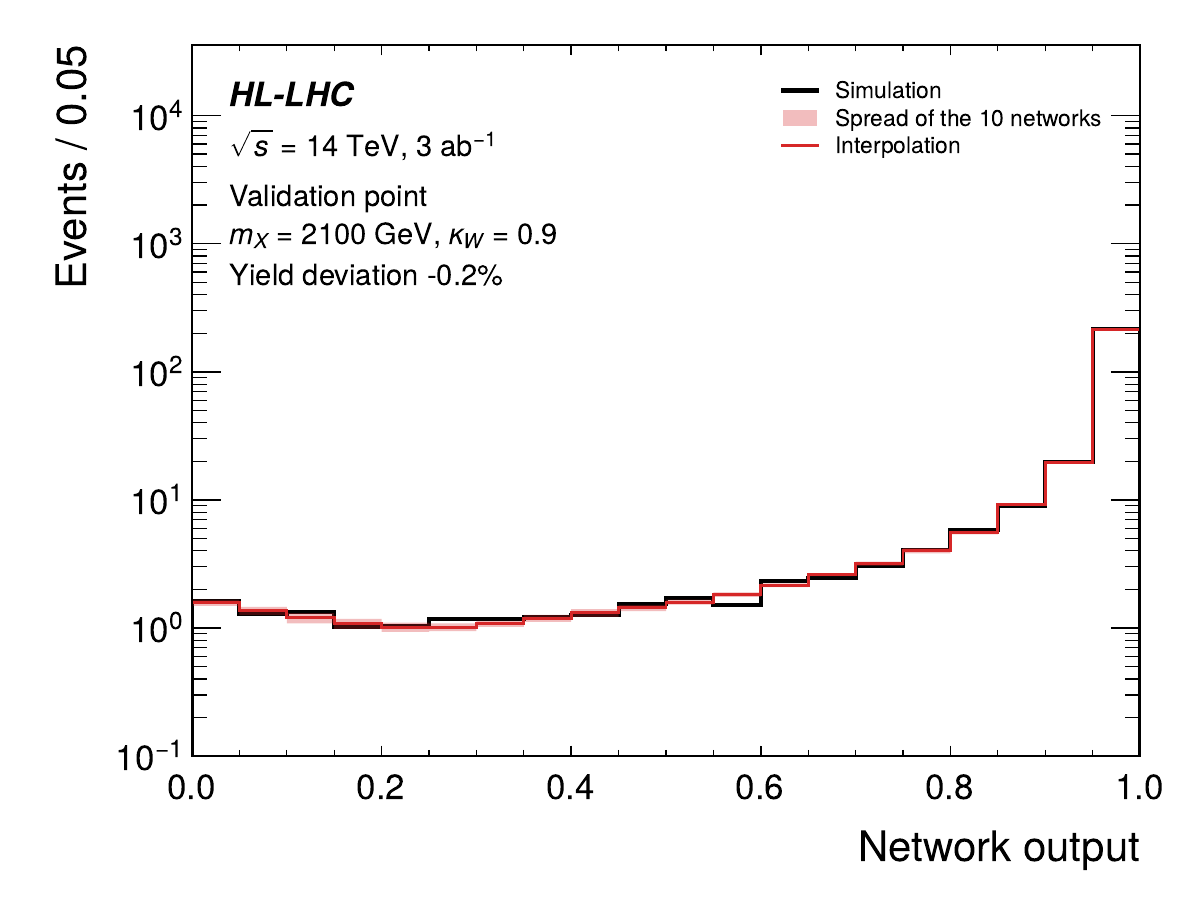}\\
\makebox[0.49\textwidth]{(a)}\hfill\makebox[0.49\textwidth]{(b)}\\[1ex]
\includegraphics[width=0.49\textwidth]{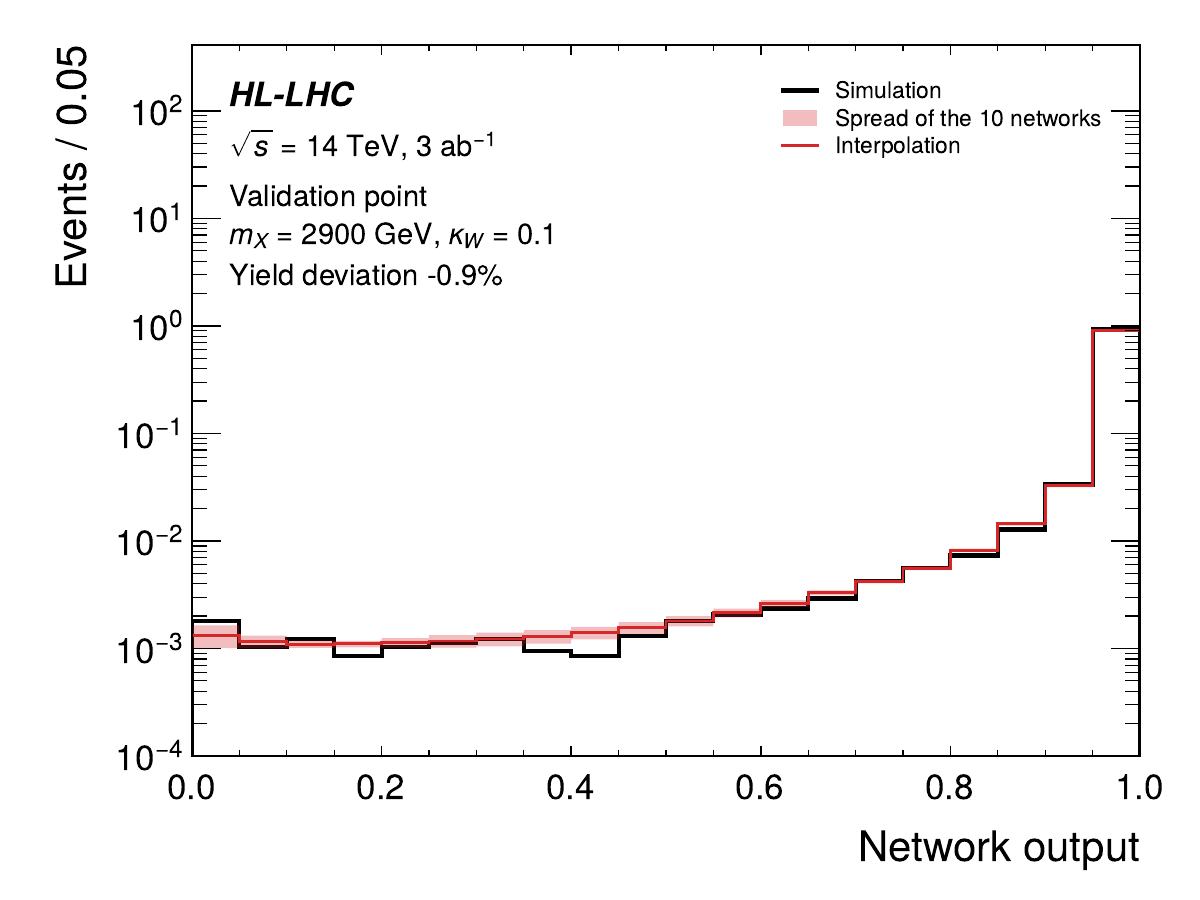}\hfill
\includegraphics[width=0.49\textwidth]{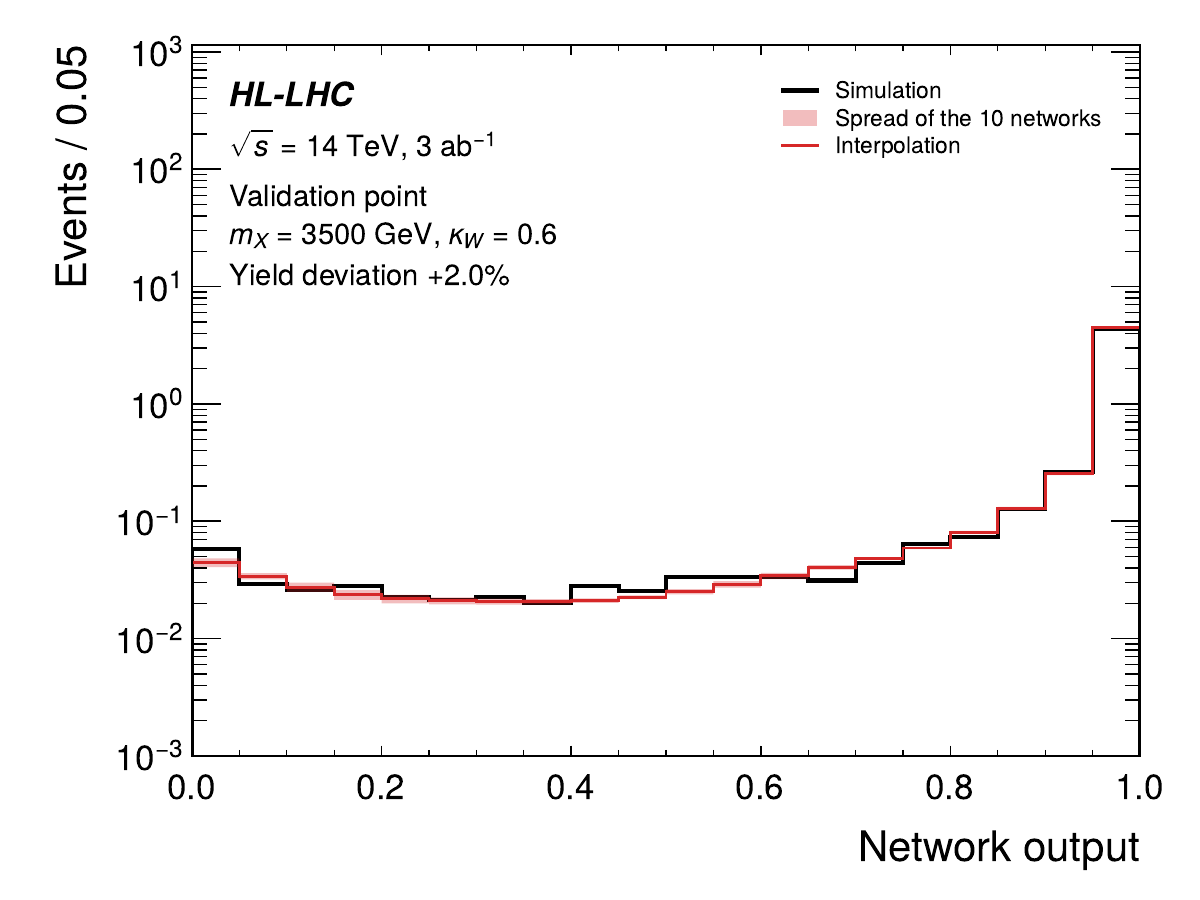}\\
\makebox[0.49\textwidth]{(c)}\hfill\makebox[0.49\textwidth]{(d)}
\caption{Signal histogram of the network output at the four validation points, (a) $m_X = 1000$~GeV, $\kappa_W = 0.4$; (b) 2100~GeV, 0.9; (c) 2900~GeV, 0.1; (d) 3500~GeV, 0.6: simulation (black), interpolation (red) and the spread of the ten networks (band). For display, the histograms are given in bins of width 0.05, as the expected number of events at 3~ab$^{-1}$.}
\label{fig:interp_validation}
\end{figure*}

The model with the size chosen in this way is compared with the simulation at the four validation points (Fig.~\ref{fig:interp_validation}, Table~\ref{tab:validation}). The agreement in the fine bins is measured with
\begin{equation}
\chi^{2} = \sum_{i}\frac{(y_i - n_i)^{2}}{w_i \max(y_i, n_i)},
\label{eq:chi2}
\end{equation}
where the sum runs over the bins in which the prediction or the simulation contains at least five events; the number of these bins is ndf. The shapes agree with the simulation within the MC statistics in the fine bins. The deviations in the total yield have both signs and are at most 2.0\%; the MC statistical uncertainty of the simulation is 0.7--0.9\%. The interpolation uncertainty measured from these deviations is added to the likelihood in Sec.~\ref{sec:likelihood}.

\begin{table}[tb]
\caption{Validation of the interpolation at the four validation points: the deviation in the total yield (prediction/simulation $-1$) and the MC statistical uncertainty of the simulation; the $\chi^{2}$/ndf of Eq.~(\ref{eq:chi2}) in the fine bins (bins that contain at least five events in the prediction or in the simulation); the change of the expected upper limit on $\mu$ obtained with the predicted signal relative to the one obtained with the simulated signal (in the fit bins of the simulated signal, with $\delta = 0$ and only the MC statistical uncertainty of the background). $\mu$ and $\delta$ are defined in Sec.~\ref{sec:likelihood}.}
\label{tab:validation}
\footnotesize
\centering\begin{minipage}{\tabw}
\begin{ruledtabular}
\begin{tabular}{rrrrcr}
$m_X$ [GeV] & $\kappa_W$ & Yield [\%] & MC [\%] & $\chi^{2}$/ndf & Limit [\%] \\
\hline
1000 & 0.4 & $+1.9$ & 0.7 & 522/555 & $-3.1$ \\
2100 & 0.9 & $-0.2$ & 0.8 & 204/233 & $+0.2$ \\
2900 & 0.1 & $-0.9$ & 0.9 & 99/109 & $+1.8$ \\
3500 & 0.6 & $+2.0$ & 0.9 & 169/181 & $-3.0$ \\
\end{tabular}
\end{ruledtabular}
\end{minipage}
\end{table}
\section{Statistical analysis}
\label{sec:statistics}

The expected exclusion limits and the discovery significance are calculated at every grid point from the binned likelihood of the network output.

\subsection{Likelihood model}
\label{sec:likelihood}

\begin{figure}[tb]
\centering
\includegraphics[width=\figw]{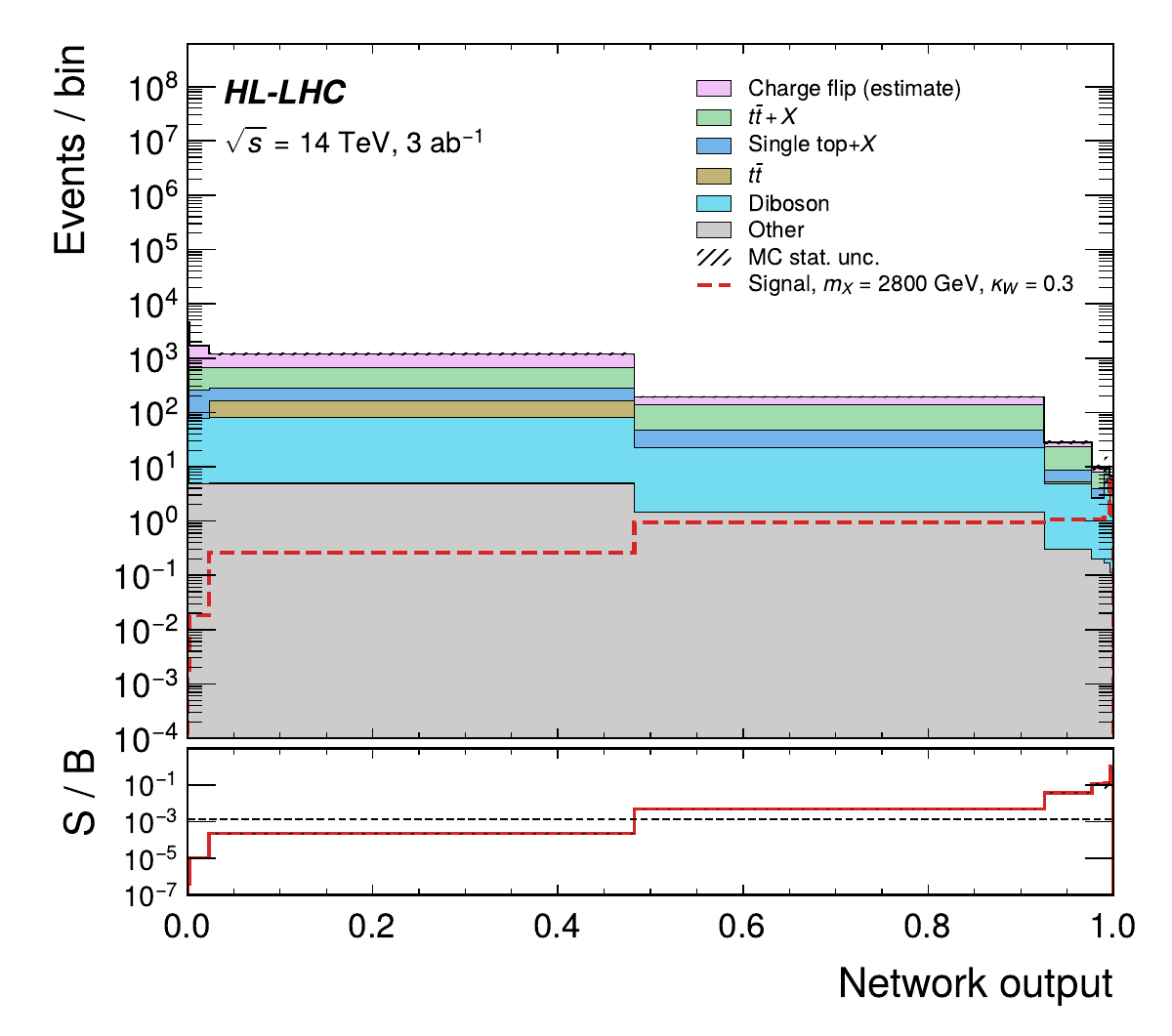}
\caption{Network output in the fit bins at the point $m_X = 2800$~GeV, $\kappa_W = 0.3$: the background, split into its categories and stacked (with the MC statistical uncertainty), and the signal obtained by interpolation, as the expected number of events at 3~ab$^{-1}$. The lower panel shows the signal-to-background ratio in each bin and in the whole distribution (dashed). The ``Other'' component in the figure is the sum of the background samples that are not shown separately; the ``$+X$'' in the category names denotes other accompanying particles.}
\label{fig:fitinput}
\end{figure}

For the fit, the 1500 fine bins of the network output are merged at every grid point, starting from the most signal-like end. A bin is widened until the condition $10 f_\mathrm{s} + 5 f_\mathrm{b} > 1$ ($f_\mathrm{s}$ and $f_\mathrm{b}$ are the fractions of the total signal and of the total background that fall into that bin) and at least five expected background events are satisfied~\cite{ATLAS:2022xzm}. The points contain between 6 and 14 bins (median 10). An example of the fit input is shown in Fig.~\ref{fig:fitinput}; the signal-to-background ratio is largest in the highest bins of the network output.

The binned likelihood is built in the HistFactory~\cite{Cranmer:2012sba} form with pyhf~\cite{Heinrich:2021gyp},
\begin{equation}
L(\mu, \bm{\theta}) = \prod_{i} \mathrm{Pois}\bigl(N_i \mid \mu s_i(\bm{\theta}) + b_i(\bm{\theta})\bigr) \prod_{j} C_j(\theta_j).
\label{eq:likelihood}
\end{equation}
Here $N_i$ is the number of events in bin $i$, $s_i$ and $b_i$ are the expected signal and background in that bin, $\mu$ is the ratio of the amount of signal to the value predicted by the model (signal strength), and $\bm{\theta}$ are the nuisance parameters of the uncertainties, each with a constraint term $C_j$. The following uncertainties are included in the likelihood:
\begin{itemize}
\item The MC statistical uncertainty of the background in each bin, with one parameter per bin~\cite{Conway:2011in}.
\item The MC statistical uncertainty of the signal at the 24 simulated points.
\item The background uncertainty $\delta$: 0\%, 10\% or 20\% of the total background in each bin, independent from bin to bin. These scenarios are chosen for comparison with earlier phenomenological studies~\cite{Canbay:2023vmj,Liu:2024hvp}. The independence from bin to bin prevents the fit from constraining the uncertainty with the bins in which the background dominates. For comparison, $\delta$ is also applied as a single normalization term on the whole background (Sec.~\ref{sec:results}).
\item The interpolation uncertainty at the 236 points predicted by interpolation: a normalization term and a tilt term, linear in the cumulative signal fraction, that preserves the total yield.
\end{itemize}

The interpolation uncertainty is measured from the four validation points. The deviation $d_k$ at each point contains both the error of the network and the MC fluctuation of the validation sample. The error of the network, $\tau$, is separated with the maximum-likelihood fit of a random-effects model~\cite{DerSimonian:1986}, which assumes that the deviations follow a Gaussian distribution with zero mean and variance $u_k^{2} + \tau^{2}$; $u_k$ is the MC statistical uncertainty of the deviation. For the normalization term, $d_k$ is the deviation in the total yield. The tilt term multiplies the content of the signal in each fit bin by $1 + c\,(z - \bar{z})$, preserving the total yield; $z$ is the cumulative fraction of the predicted signal at the bin center, and $\bar{z}$ is its signal-weighted average. The tilt coefficient $c$ is fitted in the fit bins of each validation point and enters the same model as $d_k$. As a conservative choice, the upper end of the 68\% profile-likelihood interval is taken as the 1$\sigma$ value of each term: 2.04\% for the normalization (maximum-likelihood value 1.23\%) and 0.0826 (0.0499) for the tilt coefficient $c$. Including these two terms raises the expected upper limit on $\mu$ at $\delta = 0$ by 0.08--0.14\%, depending on the grid point.

The expected limits are calculated with the $\mathrm{CL}_\mathrm{s}$ method~\cite{Read:2002hq}, with the test statistic $\tilde{q}_\mu$. With
\begin{equation}
\mathrm{CL}_\mathrm{s} = \frac{p_{\mathrm{s+b}}}{1 - p_\mathrm{b}},
\label{eq:cls}
\end{equation}
where $p_{\mathrm{s+b}}$ and $p_\mathrm{b}$ are the $p$-values of the signal-plus-background and background-only hypotheses, the limit is the value of $\mu$ for which $\mathrm{CL}_\mathrm{s} = 0.05$. The expected limit and the $\pm 1\sigma$ band are obtained with the asymptotic formulas on the background-only Asimov data~\cite{Cowan:2010js,ATLAS:2011tau}. A point whose expected limit is $\mu < 1$ is expected to be excluded at 95\% confidence level (CL). The expected discovery significance is calculated with the same model, with the test statistic for discovery~\cite{Cowan:2010js},
\begin{equation}
q_0 = -2\ln\frac{L(0, \hat{\hat{\bm{\theta}}})}{L(\hat{\mu}, \hat{\bm{\theta}})}
\label{eq:q0}
\end{equation}
for $\hat{\mu} \ge 0$, and $q_0 = 0$ otherwise. Here $\hat{\mu}$ and $\hat{\bm{\theta}}$ are the values that maximize $L$, and $\hat{\hat{\bm{\theta}}}$ maximizes $L$ for $\mu = 0$. In the asymptotic approximation the median expected significance is
\begin{equation}
Z = \sqrt{q_{0,\mathrm{A}}},
\label{eq:z}
\end{equation}
where $q_{0,\mathrm{A}}$ is the value of $q_0$ on the $\mu = 1$ Asimov data~\cite{Cowan:2010js}. For a single bin in which $\delta$ is the only uncertainty, Eq.~(\ref{eq:z}) reduces to the counting formula used in Ref.~\cite{Canbay:2023vmj}. The limit contours and the mass limits are found by linear interpolation, between the grid points, of the $\ln\mu$ values for the exclusion and of the $\ln Z$ values for the discovery in the $(\ln\kappa_W, m_X)$ plane.

\subsection{Closure and pseudo-experiment checks}
\label{sec:checks}

The two approximations on which the results rely, the signal interpolation and the asymptotic formulas, are tested separately. The effect of the interpolation on the limits is tested directly at the four validation points: when the predicted signal is used instead of the simulated signal, the expected limit on $\mu$ changes by $-3.1$\%, $+0.2$\%, $+1.8$\% and $-3.0$\% (Table~\ref{tab:validation}). At $\delta = 0$, a change of 3\% in the expected limit on $\mu$ corresponds to a shift of 13--19~GeV in the expected mass limit along $\kappa_W = 0.1$--$0.4$.

The asymptotic approximation is validated with pseudo-experiments. At 15 grid points next to the expected limit for $\kappa_W = 0.1$--$0.4$, the average $\mathrm{CL}_\mathrm{s}$ calculated with 2000 pseudo-experiments at the asymptotic median limit is $0.0541 \pm 0.0020$, $0.0490 \pm 0.0020$ and $0.0494 \pm 0.0019$ for $\delta = 0$, 10\% and 20\%, respectively; it differs from the expected value of 0.05 by at most 0.0041. The $\pm 1\sigma$ band is also calculated with pseudo-experiments, at 58 grid points next to the band edges for $\kappa_W = 0.1$--$0.5$, as the 15.87\% and 84.13\% quantiles of the limit distribution of background-only pseudo-experiments~\cite{ATLAS:2011tau}. In terms of mass, along $\kappa_W = 0.1$--$0.4$ the upper edge of the asymptotic band is 29--47~GeV above the pseudo-experiment result (whose uncertainty is 5--16~GeV); its lower edge is between 29~GeV below and 4~GeV above it. The asymptotic band is shown in the results.

The asymptotic discovery calculation is also validated with pseudo-experiments. For each $\delta$, $10^{5}$ background-only and 5000 signal-plus-background pseudo-experiments are generated at six grid points next to the $3\sigma$ or $5\sigma$ reach for $\delta = 0$, with the nuisance parameters kept at their nominal values and the auxiliary data drawn randomly~\cite{Cowan:2010js}. The fraction of background-only pseudo-experiments that exceed the asymptotic $3\sigma$ threshold ($q_0 = 9$) corresponds to a significance of 2.96--3.03, 2.93--3.00 and 2.89--3.00 for $\delta = 0$, 10\% and 20\%, respectively (statistical uncertainty $\pm 0.03$). In the signal-plus-background pseudo-experiments the significance found from the median of $q_0$ differs by at most $0.06\sigma$ from the value found with the Asimov data.
\section{Results}
\label{sec:results}

\begin{figure}[tb]
\centering
\includegraphics[width=\figw]{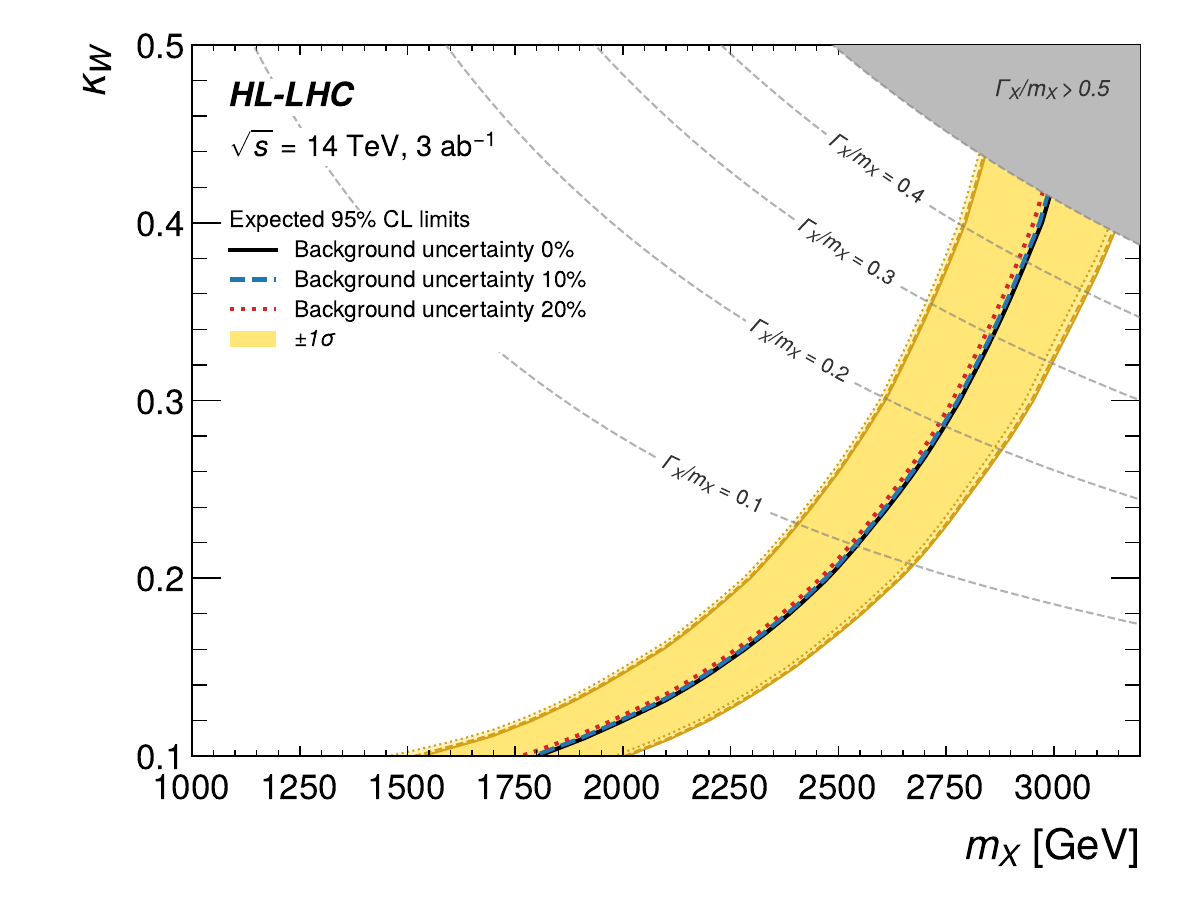}
\caption{Expected 95\% CL exclusion limits in the $(m_X, \kappa_W)$ plane at the HL-LHC ($\sqrt{s} = 14$~TeV, 3~ab$^{-1}$), for the background uncertainty $\delta = 0$, 10\% and 20\%; the bands are $\pm 1\sigma$. The region to the left of each curve is expected to be excluded. The dashed gray lines show constant values of $\Gamma_X/m_X$, and the gray region shows $\Gamma_X/m_X > 0.5$.}
\label{fig:exclusion}
\end{figure}

\begin{figure}[tb]
\centering
\includegraphics[width=\figw]{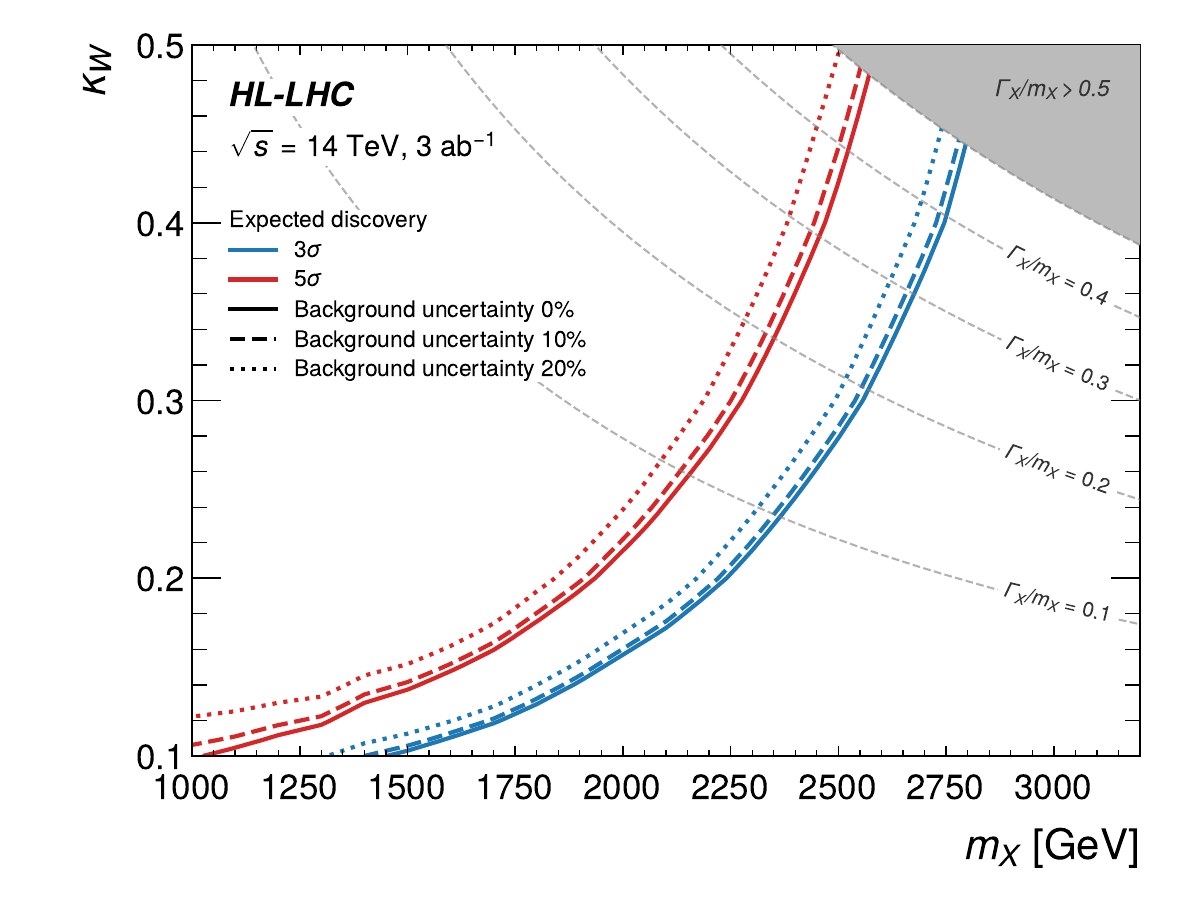}
\caption{Expected 3$\sigma$ evidence (blue) and 5$\sigma$ discovery (red) reach in the $(m_X, \kappa_W)$ plane; the line style shows $\delta$ (solid 0\%, dashed 10\%, dotted 20\%). The dashed gray lines and the gray region are as in Fig.~\ref{fig:exclusion}.}
\label{fig:discovery}
\end{figure}

The expected 95\% CL exclusion region is shown in Fig.~\ref{fig:exclusion}, and the expected 3$\sigma$ evidence and 5$\sigma$ discovery reach in Fig.~\ref{fig:discovery}. The mass limits and the discovery reaches along lines of constant $\kappa_W$ and constant $\Gamma_X/m_X$ are given in Table~\ref{tab:massreach}.

\begin{table*}[tb]
\caption{Expected mass reach [GeV] along lines of constant $\kappa_W$ and constant $\Gamma_X/m_X$, for $\delta = 0$, 10\% and 20\%: 95\% CL exclusion ($\pm 1\sigma$ range in parentheses), 3$\sigma$ evidence and 5$\sigma$ discovery. The values are rounded to 10~GeV. An empty upper edge is beyond $\Gamma_X/m_X = 0.5$; ``$<1000$'' indicates that the reach is not attained in the scanned range.}
\label{tab:massreach}
\widetabfont
\begin{ruledtabular}
\begin{tabular}{lccccccccc}
 & \multicolumn{3}{c}{95\% CL exclusion} & \multicolumn{3}{c}{3$\sigma$} & \multicolumn{3}{c}{5$\sigma$} \\
 & $\delta = 0$ & 10\% & 20\% & 0 & 10\% & 20\% & 0 & 10\% & 20\% \\
\hline
$\kappa_W = 0.1$ & 1800 (1540--2010) & 1790 (1510--2000) & 1760 (1460--1980) & 1450 & 1400 & 1310 & 1030 & $<1000$ & $<1000$ \\
$\kappa_W = 0.2$ & 2480 (2300--2650) & 2470 (2290--2640) & 2460 (2280--2630) & 2240 & 2220 & 2170 & 1940 & 1910 & 1840 \\
$\kappa_W = 0.3$ & 2780 (2610--2950) & 2780 (2610--2950) & 2770 (2600--2930) & 2560 & 2540 & 2490 & 2280 & 2250 & 2190 \\
$\kappa_W = 0.4$ & 2970 (2800--) & 2970 (2790--) & 2950 (2780--) & 2750 & 2730 & 2680 & 2470 & 2440 & 2380 \\
$\Gamma_X/m_X = 0.1$ & 2540 (2410--2680) & 2540 (2410--2670) & 2530 (2400--2660) & 2370 & 2350 & 2320 & 2150 & 2140 & 2090 \\
$\Gamma_X/m_X = 0.2$ & 2750 (2610--2880) & 2740 (2610--2880) & 2730 (2600--2860) & 2570 & 2560 & 2520 & 2350 & 2330 & 2280 \\
$\Gamma_X/m_X = 0.3$ & 2860 (2720--3000) & 2860 (2710--2990) & 2850 (2710--2980) & 2680 & 2660 & 2620 & 2460 & 2440 & 2390 \\
$\Gamma_X/m_X = 0.4$ & 2940 (2790--3080) & 2930 (2790--3070) & 2920 (2780--3060) & 2750 & 2740 & 2690 & 2520 & 2500 & 2450 \\
$\Gamma_X/m_X = 0.5$ & 2990 (2840--3140) & 2990 (2840--3140) & 2980 (2830--3130) & 2800 & 2780 & 2740 & 2570 & 2550 & 2500 \\
\end{tabular}
\end{ruledtabular}
\end{table*}

For $\delta = 0$, masses up to 1800, 2480, 2780 and 2970~GeV are expected to be excluded at $\kappa_W = 0.1$, 0.2, 0.3 and 0.4, respectively. Along the lines of constant width the limit is 2540~GeV at $\Gamma_X/m_X = 0.1$ and 2990~GeV at $0.5$. The bin-to-bin independent $\delta = 20\%$ lowers these limits by at most 40~GeV for $\kappa_W = 0.1$--$0.4$; the effect is largest at the lowest coupling. When the same uncertainty is applied as a single normalization term on the whole background, 10\% and 20\% give the same central limits, and the limits decrease by at most 4~GeV relative to $\delta = 0$.

At $\delta = 0$, 5$\sigma$ discovery is expected up to 1940, 2280 and 2470~GeV for $\kappa_W = 0.2$, 0.3 and 0.4; the 3$\sigma$ reach at the same couplings is 2240, 2560 and 2750~GeV. At $\kappa_W = 0.1$, 5$\sigma$ discovery is expected up to 1030~GeV at $\delta = 0$, and it is not reached in the scanned range ($m_X \ge 1000$~GeV) at $\delta = 10\%$ and 20\%. The effect of the background uncertainty on the discovery is larger than on the exclusion and is more pronounced at low mass: the ratio of the significance at $\delta = 20\%$ to that at $\delta = 0$ is 0.69 at the point ($m_X = 1000$~GeV, $\kappa_W = 0.1$) and 0.93 at the point ($m_X = 3500$~GeV, $\kappa_W = 0.1$).

These results extend clearly beyond the existing experimental limits. In single production, the limits given by CMS with 35.9~fb$^{-1}$ for a left-handed $X$ are 920, 1300 and 1450~GeV at $\Gamma_X/m_X = 0.1$, 0.2 and 0.3~\cite{CMS:2018dcw}; in this work the limits expected at the HL-LHC for the same widths are higher, at 2540, 2750 and 2860~GeV. These values are also above the 1190--1630~GeV reached by the pair-production searches at 13~TeV~\cite{ATLAS:2018alq,CMS:2018ubm,ATLAS:2022tla,CMS:2026hbo}.

Without background uncertainty, for the left-handed coupling and the same final state the earlier projection~\cite{Han:2023jzm} predicts the exclusion of the values $\kappa > 0.17$ at $m_X = 2000$~GeV; in this work the values $\kappa_W > 0.12$ are expected to be excluded at the same mass.
\section{Conclusions}
\label{sec:conclusions}

The sensitivity of the HL-LHC ($\sqrt{s} = 14$~TeV, 3~ab$^{-1}$) to single production of the vectorlike quark $X$ with charge $5/3$ was studied for the left-handed coupling and the same-sign dilepton final state, taking the width of $X$ into account, in the $(m_X, \kappa_W)$ plane and in the region $\Gamma_X/m_X \le 0.5$. Without background uncertainty, masses up to 1800 (2970)~GeV are expected to be excluded at 95\% confidence level for $\kappa_W = 0.1$ (0.4), and 5$\sigma$ discovery is expected up to 1030 (2470)~GeV. Along the lines of constant $\Gamma_X/m_X$ the exclusion limit rises from 2540~GeV at 0.1 to 2990~GeV at 0.5; a bin-to-bin independent background uncertainty of 20\% lowers the exclusion limits by at most 40~GeV.

The limits expected at fixed width are above the existing limits in single production~\cite{CMS:2018dcw} at the same widths ($\Gamma_X/m_X = 0.1$, 0.2 and 0.3); all the limits in this work also exceed the 1190--1630~GeV reached by the pair-production searches at 13~TeV~\cite{ATLAS:2018alq,CMS:2018ubm,ATLAS:2022tla,CMS:2026hbo}.

These results are obtained from the simulation at 24 points: the points chosen with a design of experiments, a single parametrized classifier valid over the whole plane, and a template interpolation validated at points outside the training have made the binned likelihood analysis possible at all 260 points. The effect of the interpolation on the expected limit is at most 3.1\% at the validation points. The same approach can also be applied to other searches in which the results have to be given in a parameter plane.

\begin{acknowledgments}
The author thanks the Ankara University ATLAS VLQ group for fruitful scientific discussions and valuable contributions. The numerical calculations reported in this work were performed at the ARF computing infrastructure of the TÜBİTAK ULAKBİM High Performance and Grid Computing Center (TRUBA).

Claude (Anthropic; Opus 5.5, Fable 5.2) was used to assist in the literature search, the editing of the text, and the data analysis scripting. All AI-assisted outputs were reviewed and verified by the author.
\end{acknowledgments}

\bibliography{references}

@article{Fuks:2016ftf,
    author = "Fuks, Benjamin and Shao, Hua-Sheng",
    title = "{QCD next-to-leading-order predictions matched to parton showers for vector-like quark models}",
    eprint = "1610.04622",
    archivePrefix = "arXiv",
    primaryClass = "hep-ph",
    reportNumber = "CERN-TH-2016-210, MCNET-16-38",
    doi = "10.1140/epjc/s10052-017-4686-z",
    journal = "Eur. Phys. J. C",
    volume = "77",
    number = "2",
    pages = "135",
    year = "2017"
}

@article{Contino:2008hi,
    author = "Contino, Roberto and Servant, Geraldine",
    title = "{Discovering the top partners at the LHC using same-sign dilepton final states}",
    eprint = "0801.1679",
    archivePrefix = "arXiv",
    primaryClass = "hep-ph",
    reportNumber = "CERN-PH-TH-2007-233, SACLAY-T07-149",
    doi = "10.1088/1126-6708/2008/06/026",
    journal = "J. High Energy Phys.",
    volume = "2008",
    number = "06",
    pages = "026",
    year = "2008"
}

@article{ATLAS:2022xzm,
    author = "Aad, Georges and others",
    collaboration = "ATLAS Collaboration",
    title = "{Search for resonant and non-resonant Higgs boson pair production in the $ b\overline{b}{\tau}^{+}{\tau}^{-} $ decay channel using 13 TeV pp collision data from the ATLAS detector}",
    eprint = "2209.10910",
    archivePrefix = "arXiv",
    primaryClass = "hep-ex",
    reportNumber = "CERN-EP-2022-109",
    doi = "10.1007/JHEP07(2023)040",
    journal = "J. High Energy Phys.",
    volume = "2023",
    number = "07",
    pages = "040",
    year = "2023"
}

@article{Alwall:2007fs,
    author = "Alwall, Johan and others",
    title = "{Comparative study of various algorithms for the merging of parton showers and matrix elements in hadronic collisions}",
    eprint = "0706.2569",
    archivePrefix = "arXiv",
    primaryClass = "hep-ph",
    reportNumber = "SLAC-PUB-12604, CERN-PH-TH-2007-066, LU-TP-07-13, KA-TP-06-2007, DCPT-07-62, IPPP-07-31",
    doi = "10.1140/epjc/s10052-007-0490-5",
    journal = "Eur. Phys. J. C",
    volume = "53",
    pages = "473--500",
    year = "2008"
}

@article{Bohm:2013gla,
    author = "Bohm, G. and Zech, G.",
    title = "{Statistics of weighted Poisson events and its applications}",
    eprint = "1309.1287",
    archivePrefix = "arXiv",
    primaryClass = "physics.data-an",
    doi = "10.1016/j.nima.2014.02.021",
    journal = "Nucl. Instrum. Methods Phys. Res., Sect. A",
    volume = "748",
    pages = "1--6",
    year = "2014"
}

@article{Baldi:2016fzo,
    author = "Baldi, Pierre and Cranmer, Kyle and Faucett, Taylor and Sadowski, Peter and Whiteson, Daniel",
    title = "{Parameterized neural networks for high-energy physics}",
    eprint = "1601.07913",
    archivePrefix = "arXiv",
    primaryClass = "hep-ex",
    doi = "10.1140/epjc/s10052-016-4099-4",
    journal = "Eur. Phys. J. C",
    volume = "76",
    number = "5",
    pages = "235",
    year = "2016"
}

@article{Aguilar-Saavedra:2013qpa,
    author = "Aguilar-Saavedra, J. A. and Benbrik, R. and Heinemeyer, S. and P{\'e}rez-Victoria, M.",
    title = "{Handbook of vectorlike quarks: Mixing and single production}",
    eprint = "1306.0572",
    archivePrefix = "arXiv",
    primaryClass = "hep-ph",
    doi = "10.1103/PhysRevD.88.094010",
    journal = "Phys. Rev. D",
    volume = "88",
    number = "9",
    pages = "094010",
    year = "2013"
}

@article{Agashe:2006at,
    author = "Agashe, Kaustubh and Contino, Roberto and Da Rold, Leandro and Pomarol, Alex",
    title = "{A Custodial symmetry for $Zb \bar b$}",
    eprint = "hep-ph/0605341",
    archivePrefix = "arXiv",
    reportNumber = "CERN-PH-TH-2006-104, UAB-FT-603, SU-4252-829",
    doi = "10.1016/j.physletb.2006.08.005",
    journal = "Phys. Lett. B",
    volume = "641",
    pages = "62--66",
    year = "2006"
}

@inproceedings{Conway:2011in,
    author = "Conway, J. S.",
    title = "{Incorporating Nuisance Parameters in Likelihoods for Multisource Spectra}",
    booktitle = "{PHYSTAT 2011}",
    eprint = "1103.0354",
    archivePrefix = "arXiv",
    primaryClass = "physics.data-an",
    doi = "10.5170/CERN-2011-006.115",
    pages = "115--120",
    year = "2011",
    publisher = "CERN",
    address = "Geneva"
}

@article{Canbay:2023vmj,
    author = "Canbay, A. C. and Cakir, O.",
    title = "{Investigating the single production of vectorlike quarks decaying into a top quark and W boson through hadronic channels at the HL-LHC}",
    eprint = "2307.12883",
    archivePrefix = "arXiv",
    primaryClass = "hep-ph",
    doi = "10.1103/PhysRevD.108.095006",
    journal = "Phys. Rev. D",
    volume = "108",
    number = "9",
    pages = "095006",
    year = "2023"
}

@article{CMS:2018dcw,
    author = "Sirunyan, Albert M and others",
    collaboration = "CMS Collaboration",
    title = "{Search for single production of vector-like quarks decaying to a top quark and a W boson in proton-proton collisions at $\sqrt{s} =$ 13 TeV}",
    eprint = "1809.08597",
    archivePrefix = "arXiv",
    primaryClass = "hep-ex",
    reportNumber = "CMS-B2G-17-018, CERN-EP-2018-230",
    doi = "10.1140/epjc/s10052-019-6556-3",
    journal = "Eur. Phys. J. C",
    volume = "79",
    pages = "90",
    year = "2019"
}

@article{Liu:2024hvp,
    author = "Liu, Yao-Bei and Hu, Bo and Li, Chao-Zheng",
    title = "{Single production of vectorlike quarks with charge 5/3 at the 14 TeV LHC}",
    eprint = "2402.01248",
    archivePrefix = "arXiv",
    primaryClass = "hep-ph",
    doi = "10.1016/j.nuclphysb.2024.116667",
    journal = "Nucl. Phys. B",
    volume = "1007",
    pages = "116667",
    year = "2024"
}

@article{Bertone:2016mdy,
    author = "Bertone, Gianfranco and Deisenroth, Marc Peter and Kim, Jong Soo and Liem, Sebastian and Ruiz de Austri, Roberto and Welling, Max",
    title = "{Accelerating the BSM interpretation of LHC data with machine learning}",
    eprint = "1611.02704",
    archivePrefix = "arXiv",
    primaryClass = "hep-ph",
    doi = "10.1016/j.dark.2019.100293",
    journal = "Phys. Dark Universe",
    volume = "24",
    pages = "100293",
    year = "2019"
}

@misc{CMS:2026hbo,
    author = "Gevorgyan, Arzunik and others",
    collaboration = "CMS Collaboration",
    title = "{Search for heavy top quark partners with charge 5/3 in the single-lepton final state in proton-proton collisions at $\sqrt{s}$ = 13 TeV}",
    eprint = "2611.14335",
    archivePrefix = "arXiv",
    primaryClass = "hep-ex",
    reportNumber = "CMS-B2G-24-005, CERN-EP-2026-251, CMS-B2G-24-005-003",
    month = "11",
    year = "2026"
}

@article{deFavereau:2013fsa,
    author = "de Favereau, J. and Delaere, C. and Demin, P. and Giammanco, A. and Lema{\^\i}tre, V. and Mertens, A. and Selvaggi, M.",
    collaboration = "DELPHES 3 Collaboration",
    title = "{DELPHES 3, A modular framework for fast simulation of a generic collider experiment}",
    eprint = "1307.6346",
    archivePrefix = "arXiv",
    primaryClass = "hep-ex",
    doi = "10.1007/JHEP02(2014)057",
    journal = "J. High Energy Phys.",
    volume = "2014",
    number = "02",
    pages = "057",
    year = "2014"
}

@article{Alwall:2014hca,
    author = "Alwall, J. and Frederix, R. and Frixione, S. and Hirschi, V. and Maltoni, F. and Mattelaer, O. and Shao, H. -S. and Stelzer, T. and Torrielli, P. and Zaro, M.",
    title = "{The automated computation of tree-level and next-to-leading order differential cross sections, and their matching to parton shower simulations}",
    eprint = "1405.0301",
    archivePrefix = "arXiv",
    primaryClass = "hep-ph",
    reportNumber = "CERN-PH-TH-2014-064, CP3-14-18, LPN14-066, MCNET-14-09, ZU-TH-14-14",
    doi = "10.1007/JHEP07(2014)079",
    journal = "J. High Energy Phys.",
    volume = "2014",
    number = "07",
    pages = "079",
    year = "2014"
}

@article{Baak:2014fta,
    author = "Baak, Max and Gadatsch, Stefan and Harrington, Robert and Verkerke, Wouter",
    title = "{Interpolation between multi-dimensional histograms using a new non-linear moment morphing method}",
    eprint = "1410.7388",
    archivePrefix = "arXiv",
    primaryClass = "physics.data-an",
    reportNumber = "NIMA57112",
    doi = "10.1016/j.nima.2014.10.033",
    journal = "Nucl. Instrum. Methods Phys. Res., Sect. A",
    volume = "771",
    pages = "39--48",
    year = "2015"
}

@article{CMS:2018ubm,
    author = "Sirunyan, Albert M and others",
    collaboration = "CMS Collaboration",
    title = "{Search for top quark partners with charge 5/3 in the same-sign dilepton and single-lepton final states in proton-proton collisions at $ \sqrt{s}=13 $ TeV}",
    eprint = "1810.03188",
    archivePrefix = "arXiv",
    primaryClass = "hep-ex",
    reportNumber = "CMS-B2G-17-014, CERN-EP-2018-258",
    doi = "10.1007/JHEP03(2019)082",
    journal = "J. High Energy Phys.",
    volume = "2019",
    number = "03",
    pages = "082",
    year = "2019"
}

@article{ATLAS:2022tla,
    author = "Aad, Georges and others",
    collaboration = "ATLAS Collaboration",
    title = "{Search for pair-produced vector-like top and bottom partners in events with large missing transverse momentum in pp collisions with the ATLAS detector}",
    eprint = "2212.05263",
    archivePrefix = "arXiv",
    primaryClass = "hep-ex",
    reportNumber = "CERN-EP-2022-201",
    doi = "10.1140/epjc/s10052-023-11790-7",
    journal = "Eur. Phys. J. C",
    volume = "83",
    number = "8",
    pages = "719",
    year = "2023"
}

@article{ATLAS:2024auw,
    author = "Aad, Georges and others",
    collaboration = "ATLAS Collaboration",
    title = "{Search for a resonance decaying into a scalar particle and a Higgs boson in the final state with two bottom quarks and two photons in proton{\textendash}proton collisions at $ \sqrt{s} $ = 13 TeV with the ATLAS detector}",
    eprint = "2404.12915",
    archivePrefix = "arXiv",
    primaryClass = "hep-ex",
    reportNumber = "CERN-EP-2024-072",
    doi = "10.1007/JHEP11(2024)047",
    journal = "J. High Energy Phys.",
    volume = "2024",
    number = "11",
    pages = "047",
    year = "2024"
}

@article{Mrazek:2009yu,
    author = "Mrazek, Jan and Wulzer, Andrea",
    title = "{A Strong Sector at the LHC: Top Partners in Same-Sign Dileptons}",
    eprint = "0909.3977",
    archivePrefix = "arXiv",
    primaryClass = "hep-ph",
    doi = "10.1103/PhysRevD.81.075006",
    journal = "Phys. Rev. D",
    volume = "81",
    pages = "075006",
    year = "2010"
}

@article{Deandrea:2021vje,
    author = "Deandrea, Aldo and Flacke, Thomas and Fuks, Benjamin and Panizzi, Luca and Shao, Hua-Sheng",
    title = "{Single production of vector-like quarks: the effects of large width, interference and NLO corrections}",
    eprint = "2105.08745",
    archivePrefix = "arXiv",
    primaryClass = "hep-ph",
    reportNumber = "CTPU-PTC-21-18",
    doi = "10.1007/JHEP08(2021)107",
    journal = "J. High Energy Phys.",
    volume = "2021",
    number = "08",
    pages = "107",
    year = "2021",
    note = "Erratum: J. High Energy Phys. 2022 (11), 028"
}

@article{Anzalone:2022hrt,
    author = "Anzalone, Luca and Diotalevi, Tommaso and Bonacorsi, Daniele",
    title = "{Improving parametric neural networks for high-energy physics (and beyond)}",
    eprint = "2202.00424",
    archivePrefix = "arXiv",
    primaryClass = "hep-ex",
    doi = "10.1088/2632-2153/ac917c",
    journal = "Mach. Learn.: Sci. Technol.",
    volume = "3",
    number = "3",
    pages = "035017",
    year = "2022"
}

@article{Artoisenet:2012st,
    author = "Artoisenet, Pierre and Frederix, Rikkert and Mattelaer, Olivier and Rietkerk, Robbert",
    title = "{Automatic spin-entangled decays of heavy resonances in Monte Carlo simulations}",
    eprint = "1212.3460",
    archivePrefix = "arXiv",
    primaryClass = "hep-ph",
    reportNumber = "NIKHEF-2012-021, CERN-PH-TH-2012-329",
    doi = "10.1007/JHEP03(2013)015",
    journal = "J. High Energy Phys.",
    volume = "2013",
    number = "03",
    pages = "015",
    year = "2013"
}

@article{Knuth:2006bw,
    author = "Knuth, Kevin H.",
    title = "{Optimal data-based binning for histograms and histogram-based probability density models}",
    journal = "Digit. Signal Process.",
    volume = "95",
    pages = "102581",
    year = "2019",
    doi = "10.1016/j.dsp.2019.102581"
}

@article{CMS:2017jrd,
    author = "Sirunyan, Albert M and others",
    collaboration = "CMS Collaboration",
    title = "{Search for top squarks and dark matter particles in opposite-charge dilepton final states at $\sqrt{s}=$ 13 TeV}",
    eprint = "1711.00752",
    archivePrefix = "arXiv",
    primaryClass = "hep-ex",
    reportNumber = "CMS-SUS-17-001, CERN-EP-2017-252",
    doi = "10.1103/PhysRevD.97.032009",
    journal = "Phys. Rev. D",
    volume = "97",
    number = "3",
    pages = "032009",
    year = "2018"
}

@article{Lester:1999tx,
    author = "Lester, C. G. and Summers, D. J.",
    title = "{Measuring masses of semiinvisibly decaying particles pair produced at hadron colliders}",
    eprint = "hep-ph/9906349",
    archivePrefix = "arXiv",
    reportNumber = "CAVENDISH-HEP-99-07",
    doi = "10.1016/S0370-2693(99)00945-4",
    journal = "Phys. Lett. B",
    volume = "463",
    pages = "99--103",
    year = "1999"
}

@article{ATLAS:2018alq,
    author = "Aaboud, Morad and others",
    collaboration = "ATLAS Collaboration",
    title = "{Search for new phenomena in events with same-charge leptons and $b$-jets in $pp$ collisions at $\sqrt{s}= 13$ TeV with the ATLAS detector}",
    eprint = "1807.11883",
    archivePrefix = "arXiv",
    primaryClass = "hep-ex",
    reportNumber = "CERN-EP-2018-171",
    doi = "10.1007/JHEP12(2018)039",
    journal = "J. High Energy Phys.",
    volume = "2018",
    number = "12",
    pages = "039",
    year = "2018"
}

@article{NNPDF:2014otw,
    author = "Ball, Richard D. and others",
    collaboration = "NNPDF Collaboration",
    title = "{Parton distributions for the LHC Run II}",
    eprint = "1410.8849",
    archivePrefix = "arXiv",
    primaryClass = "hep-ph",
    reportNumber = "EDINBURGH-2014-15, IFUM-1034-FT, CERN-PH-TH-2013-253, OUTP-14-11P, CAVENDISH-HEP-14-11",
    doi = "10.1007/JHEP04(2015)040",
    journal = "J. High Energy Phys.",
    volume = "2015",
    number = "04",
    pages = "040",
    year = "2015"
}

@inproceedings{Paszke:2019xhz,
    author = "Paszke, Adam and Gross, Sam and Massa, Francisco and Lerer, Adam and Bradbury, James and Chanan, Gregory and Killeen, Trevor and Lin, Zeming and Gimelshein, Natalia and Antiga, Luca and others",
    title = "{PyTorch: An imperative style, high-performance deep learning library}",
    booktitle = "{Advances in Neural Information Processing Systems 32}",
    pages = "8026--8037",
    year = "2019",
    eprint = "1912.01703",
    archivePrefix = "arXiv"
}

@inproceedings{Akiba:2019lwq,
    author = "Akiba, Takuya and Sano, Shotaro and Yanase, Toshihiko and Ohta, Takeru and Koyama, Masanori",
    title = "{Optuna: A next-generation hyperparameter optimization framework}",
    booktitle = "{Proceedings of the 25th ACM SIGKDD International Conference on Knowledge Discovery and Data Mining}",
    pages = "2623--2631",
    year = "2019",
    doi = "10.1145/3292500.3330701"
}

@article{Bierlich:2022pfr,
    author = "Bierlich, Christian and others",
    title = "{A comprehensive guide to the physics and usage of PYTHIA 8.3}",
    eprint = "2203.11601",
    archivePrefix = "arXiv",
    primaryClass = "hep-ph",
    reportNumber = "LU-TP 22-16, MCNET-22-04, FERMILAB-PUB-22-227-SCD",
    doi = "10.21468/SciPostPhysCodeb.8",
    journal = "SciPost Phys. Codeb.",
    volume = "2022",
    pages = "8",
    year = "2022"
}

@article{ATLAS:2019jvq,
    author = "Aaboud, Morad and others",
    collaboration = "ATLAS Collaboration",
    title = "{Electron reconstruction and identification in the ATLAS experiment using the 2015 and 2016 LHC proton-proton collision data at $\sqrt{s}$ = 13 TeV}",
    eprint = "1902.04655",
    archivePrefix = "arXiv",
    primaryClass = "physics.ins-det",
    reportNumber = "CERN-EP-2018-273",
    doi = "10.1140/epjc/s10052-019-7140-6",
    journal = "Eur. Phys. J. C",
    volume = "79",
    number = "8",
    pages = "639",
    year = "2019"
}

@article{ATLAS:2024xdc,
    author = "Aad, Georges and others",
    collaboration = "ATLAS Collaboration",
    title = "{Combination of searches for singly produced vectorlike top quarks in pp collisions at $\sqrt{s}=13$~TeV with the ATLAS detector}",
    eprint = "2408.08789",
    archivePrefix = "arXiv",
    primaryClass = "hep-ex",
    reportNumber = "CERN-EP-2024-203",
    doi = "10.1103/PhysRevD.111.012012",
    journal = "Phys. Rev. D",
    volume = "111",
    number = "1",
    pages = "012012",
    year = "2025"
}

@article{Buchkremer:2013bha,
    author = "Buchkremer, Mathieu and Cacciapaglia, Giacomo and Deandrea, Aldo and Panizzi, Luca",
    title = "{Model Independent Framework for Searches of Top Partners}",
    eprint = "1305.4172",
    archivePrefix = "arXiv",
    primaryClass = "hep-ph",
    reportNumber = "LYCEN-2013-03, SHEP-13-10, CP3-13-22",
    doi = "10.1016/j.nuclphysb.2013.08.010",
    journal = "Nucl. Phys. B",
    volume = "876",
    pages = "376--417",
    year = "2013"
}

@article{Cowan:2010js,
    author = "Cowan, Glen and Cranmer, Kyle and Gross, Eilam and Vitells, Ofer",
    title = "{Asymptotic formulae for likelihood-based tests of new physics}",
    eprint = "1007.1727",
    archivePrefix = "arXiv",
    primaryClass = "physics.data-an",
    doi = "10.1140/epjc/s10052-011-1554-0",
    journal = "Eur. Phys. J. C",
    volume = "71",
    pages = "1554",
    year = "2011",
    note = "Erratum: Eur. Phys. J. C 73, 2501 (2013)"
}

@article{Buckley:2014ana,
    author = {Buckley, Andy and Ferrando, James and Lloyd, Stephen and Nordstr{\"o}m, Karl and Page, Ben and R{\"u}fenacht, Martin and Sch{\"o}nherr, Marek and Watt, Graeme},
    title = "{LHAPDF6: parton density access in the LHC precision era}",
    eprint = "1412.7420",
    archivePrefix = "arXiv",
    primaryClass = "hep-ph",
    reportNumber = "GLAS-PPE-2014-05, MCNET-14-29, IPPP-14-111, DCPT-14-222",
    doi = "10.1140/epjc/s10052-015-3318-8",
    journal = "Eur. Phys. J. C",
    volume = "75",
    pages = "132",
    year = "2015"
}

@techreport{Cranmer:2012sba,
    author = "Cranmer, Kyle and Lewis, George and Moneta, Lorenzo and Shibata, Akira and Verkerke, Wouter",
    collaboration = "ROOT Collaboration",
    title = "{HistFactory: A tool for creating statistical models for use with RooFit and RooStats}",
    institution = "CERN",
    number = "CERN-OPEN-2012-016",
    month = "6",
    year = "2012",
    doi = "10.17181/CERN-OPEN-2012-016"
}

@techreport{ATLAS:2019xli,
    author = "{ATLAS Collaboration}",
    title = "{Expected performance of the ATLAS detector at the High-Luminosity LHC}",
    institution = "CERN",
    number = "ATL-PHYS-PUB-2019-005",
    year = "2019",
    url = "https://cds.cern.ch/record/2655304"
}

@techreport{ATLAS:2011tau,
    author = "{ATLAS and CMS Collaborations and LHC Higgs Combination Group}",
    title = "{Procedure for the LHC Higgs boson search combination in Summer 2011}",
    institution = "CERN",
    number = "ATL-PHYS-PUB-2011-011, CMS-NOTE-2011-005",
    month = "8",
    year = "2011",
    url = "https://cds.cern.ch/record/1379837"
}

@article{ParticleDataGroup:2026mpi,
    author = "Takahashi, F. and others",
    collaboration = "Particle Data Group",
    title = "{Review of Particle Physics}",
    doi = "10.1142/s0217751x26300115",
    journal = "Int. J. Mod. Phys. A",
    volume = "41",
    number = "22",
    pages = "2630011",
    year = "2026"
}

@article{Han:2023jzm,
    author = "Han, Jin-Zhong and Xu, Shuai and Mao, Wen-Juan and Song, Hong-Quan",
    title = "{Single production of vectorlike X quarks at the HL-LHC}",
    doi = "10.1016/j.nuclphysb.2023.116235",
    journal = "Nucl. Phys. B",
    volume = "992",
    pages = "116235",
    year = "2023"
}

@article{Heinrich:2021gyp,
    author = "Heinrich, Lukas and Feickert, Matthew and Stark, Giordon and Cranmer, Kyle",
    title = "{pyhf: pure-Python implementation of HistFactory statistical models}",
    doi = "10.21105/joss.02823",
    journal = "J. Open Source Softw.",
    volume = "6",
    number = "58",
    pages = "2823",
    year = "2021"
}

@article{Baker:1983tu,
    author = "Baker, Steve and Cousins, Robert D.",
    title = "{Clarification of the Use of Chi Square and Likelihood Functions in Fits to Histograms}",
    reportNumber = "UCLA-HEP-83-3",
    doi = "10.1016/0167-5087(84)90016-4",
    journal = "Nucl. Instrum. Methods Phys. Res.",
    volume = "221",
    pages = "437--442",
    year = "1984"
}

@article{Read:2002hq,
    author = "Read, Alexander L.",
    editor = "Whalley, M. R. and Lyons, L.",
    title = "{Presentation of search results: The $CL_s$ technique}",
    doi = "10.1088/0954-3899/28/10/313",
    journal = "J. Phys. G",
    volume = "28",
    pages = "2693--2704",
    year = "2002"
}

@article{Shang:2023ebe,
    author = "Shang, Liangliang and Sun, Kai",
    title = "{Single vector-like quark X production in the tW channel at high energy pp colliders}",
    doi = "10.1016/j.nuclphysb.2023.116185",
    journal = "Nucl. Phys. B",
    volume = "990",
    pages = "116185",
    year = "2023"
}

@article{Morris:1995,
    author = "Morris, Max D. and Mitchell, Toby J.",
    title = "{Exploratory designs for computational experiments}",
    journal = "J. Stat. Plann. Inference",
    volume = "43",
    pages = "381--402",
    year = "1995",
    doi = "10.1016/0378-3758(94)00035-T"
}

@article{Kang:2019,
    author = "Kang, Lulu",
    title = "{Stochastic coordinate-exchange optimal designs with complex constraints}",
    journal = "Qual. Eng.",
    volume = "31",
    pages = "401--416",
    year = "2019",
    doi = "10.1080/08982112.2018.1508695"
}

@article{Lu:2011,
    author = "Lu, Lu and Anderson-Cook, Christine M. and Robinson, Timothy J.",
    title = "{Optimization of designed experiments based on multiple criteria utilizing a Pareto frontier}",
    journal = "Technometrics",
    volume = "53",
    pages = "353--365",
    year = "2011",
    doi = "10.1198/TECH.2011.10087"
}

@article{DerSimonian:1986,
    author = "DerSimonian, Rebecca and Laird, Nan",
    title = "{Meta-analysis in clinical trials}",
    journal = "Control. Clin. Trials",
    volume = "7",
    pages = "177--188",
    year = "1986",
    doi = "10.1016/0197-2456(86)90046-2"
}

@misc{Canbay:VLQcalc,
    author = "Canbay, Ali Can and Cakir, Orhan",
    title = "{VLQcalc: a Python module for calculating vector-like quark couplings}",
    note = "Version 0.2.0",
    year = "2026",
    doi = "10.5281/zenodo.12594620",
    howpublished = "Zenodo"
}

@misc{Canbay:Mergen,
    author = "Canbay, Ali Can",
    title = "{Mergen: Multi-dimensional Experimental Run GENerator}",
    note = "Version 0.1.0",
    year = "2026",
    doi = "10.5281/zenodo.21420074",
    howpublished = "Zenodo"
}

@article{Lester:2014yga,
    author = "Lester, Christopher G. and Nachman, Benjamin",
    title = "{Bisection-based asymmetric M$_{T2}$ computation: a higher precision calculator than existing symmetric methods}",
    eprint = "1411.4312",
    archivePrefix = "arXiv",
    primaryClass = "hep-ph",
    reportNumber = "CAV-HEP-14-13, CAV-HEP-14/13",
    doi = "10.1007/JHEP03(2015)100",
    journal = "J. High Energy Phys.",
    volume = "2015",
    number = "03",
    pages = "100",
    year = "2015"
}

@article{Contino:2006qr,
    author = "Contino, Roberto and Da Rold, Leandro and Pomarol, Alex",
    title = "{Light custodians in natural composite Higgs models}",
    eprint = "hep-ph/0612048",
    archivePrefix = "arXiv",
    reportNumber = "UAB-FT-619, ROMA1-1445-2006",
    doi = "10.1103/PhysRevD.75.055014",
    journal = "Phys. Rev. D",
    volume = "75",
    pages = "055014",
    year = "2007"
}

@article{Dissertori:2010ug,
    author = "Dissertori, Gunther and Furlan, Elisabetta and Moortgat, Filip and Nef, Pascal",
    title = "{Discovery potential of top-partners in a realistic composite Higgs model with early LHC data}",
    eprint = "1005.4414",
    archivePrefix = "arXiv",
    primaryClass = "hep-ph",
    doi = "10.1007/JHEP09(2010)019",
    journal = "J. High Energy Phys.",
    volume = "2010",
    number = "09",
    pages = "019",
    year = "2010"
}

@article{Cacciapaglia:2012dd,
    author = "Cacciapaglia, Giacomo and Deandrea, Aldo and Panizzi, Luca and Perries, Stephane and Sordini, Viola",
    title = "{Heavy Vector-like quark with charge 5/3 at the LHC}",
    eprint = "1211.4034",
    archivePrefix = "arXiv",
    primaryClass = "hep-ph",
    reportNumber = "LYCEN-2012-02",
    doi = "10.1007/JHEP03(2013)004",
    journal = "J. High Energy Phys.",
    volume = "2013",
    number = "03",
    pages = "004",
    year = "2013"
}

@article{DeSimone:2012fs,
    author = "De Simone, Andrea and Matsedonskyi, Oleksii and Rattazzi, Riccardo and Wulzer, Andrea",
    title = "{A First Top Partner Hunter's Guide}",
    eprint = "1211.5663",
    archivePrefix = "arXiv",
    primaryClass = "hep-ph",
    reportNumber = "CERN-PH-TH-2012-323, SISSA-31-2012-EP",
    doi = "10.1007/JHEP04(2013)004",
    journal = "J. High Energy Phys.",
    volume = "2013",
    number = "04",
    pages = "004",
    year = "2013"
}

@article{Matsedonskyi:2012ym,
    author = "Matsedonskyi, Oleksii and Panico, Giuliano and Wulzer, Andrea",
    title = "{Light Top Partners for a Light Composite Higgs}",
    eprint = "1204.6333",
    archivePrefix = "arXiv",
    primaryClass = "hep-ph",
    doi = "10.1007/JHEP01(2013)164",
    journal = "J. High Energy Phys.",
    volume = "2013",
    number = "01",
    pages = "164",
    year = "2013"
}

@article{Matsedonskyi:2014mna,
    author = "Matsedonskyi, Oleksii and Panico, Giuliano and Wulzer, Andrea",
    title = "{On the Interpretation of Top Partners Searches}",
    eprint = "1409.0100",
    archivePrefix = "arXiv",
    primaryClass = "hep-ph",
    reportNumber = "CERN-PH-TH-2014-160",
    doi = "10.1007/JHEP12(2014)097",
    journal = "J. High Energy Phys.",
    volume = "2014",
    number = "12",
    pages = "097",
    year = "2014"
}

@article{Backovic:2014uma,
    author = "Backovi{\'c}, Mihailo and Flacke, Thomas and Lee, Seung J. and Perez, Gilad",
    title = "{LHC Top Partner Searches Beyond the 2 TeV Mass Region}",
    eprint = "1409.0409",
    archivePrefix = "arXiv",
    primaryClass = "hep-ph",
    doi = "10.1007/JHEP09(2015)022",
    journal = "J. High Energy Phys.",
    volume = "2015",
    number = "09",
    pages = "022",
    year = "2015"
}

@article{Chen:2016yfv,
    author = "Chen, Chuan-Hung and Nomura, Takaaki",
    title = "{Single production of $X_{\pm 5/3}$ and $Y_{\mp 4/3}$ vectorlike quarks at the LHC}",
    eprint = "1603.05837",
    archivePrefix = "arXiv",
    primaryClass = "hep-ph",
    reportNumber = "KIAS-P16026",
    doi = "10.1103/PhysRevD.94.035001",
    journal = "Phys. Rev. D",
    volume = "94",
    number = "3",
    pages = "035001",
    year = "2016"
}

@article{Cacciapaglia:2018qep,
    author = "Cacciapaglia, Giacomo and Carvalho, Alexandra and Deandrea, Aldo and Flacke, Thomas and Fuks, Benjamin and Majumder, Devdatta and Panizzi, Luca and Shao, Hua-Sheng",
    title = "{Next-to-leading-order predictions for single vector-like quark production at the LHC}",
    eprint = "1811.05055",
    archivePrefix = "arXiv",
    primaryClass = "hep-ph",
    doi = "10.1016/j.physletb.2019.04.056",
    journal = "Phys. Lett. B",
    volume = "793",
    pages = "206--211",
    year = "2019"
}

@article{Berdine:2007uv,
    author = "Berdine, D. and Kauer, N. and Rainwater, D.",
    title = "{Breakdown of the Narrow Width Approximation for New Physics}",
    eprint = "hep-ph/0703058",
    archivePrefix = "arXiv",
    doi = "10.1103/PhysRevLett.99.111601",
    journal = "Phys. Rev. Lett.",
    volume = "99",
    pages = "111601",
    year = "2007"
}

@article{Gursey:1975ki,
    author = "Gursey, F. and Ramond, Pierre and Sikivie, P.",
    title = "{A Universal Gauge Theory Model Based on E6}",
    reportNumber = "YALE-3075-118",
    doi = "10.1016/0370-2693(76)90417-2",
    journal = "Phys. Lett. B",
    volume = "60",
    pages = "177--180",
    year = "1976"
}

@article{Gursey:1978fu,
    author = "Gursey, Feza and Serdaroglu, Meral",
    title = "{Basic Fermion Masses and Mixings in the $E(6)$ Model}",
    reportNumber = "COO-3075-180",
    doi = "10.1007/BF02745046",
    journal = "Lett. Nuovo Cimento",
    volume = "21",
    pages = "28",
    year = "1978"
}

@techreport{ZurbanoFernandez:2020cco,
    author = "Zurbano Fernandez, I. and others",
    title = "{High-Luminosity Large Hadron Collider (HL-LHC): Technical design report}",
    type = "CERN Yellow Reports: Monographs",
    number = "CERN-2020-010",
    institution = "CERN",
    address = "Geneva",
    doi = "10.23731/CYRM-2020-0010",
    year = "2020"
}

\end{document}